\documentclass[aps,twocolumn,superscriptaddress,nofootinbib,a4paper,longbibliography]{revtex4-2}

\usepackage{times}
\usepackage{epsfig}
\usepackage{amsfonts}
\usepackage{amsthm}
\usepackage{amssymb}
\usepackage{dsfont}
\usepackage{bm}
\usepackage{mathtools}
\usepackage{color}
\usepackage{multirow}
\usepackage[normalem]{ulem}
\newcommand{\stkout}[1]{\ifmmode\text{\sout{\ensuremath{#1}}}\else\sout{#1}\fi}
\usepackage{latexsym}
\usepackage{natbib}
\usepackage{verbatim}
\usepackage[T1]{fontenc}
\usepackage{float}
\usepackage{graphicx}
\usepackage{physics}
\usepackage{soul}
\usepackage{subcaption}
\usepackage{diagbox}
\usepackage{algorithm}
\usepackage{algpseudocode}
\usepackage{bbm}
\usepackage{tablefootnote}
\usepackage{adjustbox}
\usepackage[dvipsnames]{xcolor}
\usepackage[font=small,labelfont=bf]{caption}
\usepackage[colorlinks=true,linkcolor=blue,citecolor=magenta,urlcolor=blue]{hyperref}
\usepackage[capitalize,nameinlink]{cleveref}
\usepackage{xspace}
\usepackage[scaled=0.8]{FiraMono}

\AddToHook{cmd/appendix/before}{%
	\crefalias{section}{appendix}%
	\crefalias{subsection}{appendix}
}
\crefalias{proposition}{proposition}
\algnewcommand{\algorithmicinput}{\textbf{Input:}}
\algnewcommand{\Input}{\item[\algorithmicinput]}
\algnewcommand{\algorithmicoutput}{\textbf{Output:}}
\algnewcommand{\Output}{\item[\algorithmicoutput]}

\newtheorem{observation}{Observation}

\Crefname{appendix}{App.}{Apps.}
\Crefname{proposition}{Proposition}{Propositions}

\theoremstyle{definition}

\newcommand{\expect}[1]{\langle#1\rangle}

\renewcommand{\geq}{\geqslant}
\renewcommand{\leq}{\leqslant}

\usepackage{amssymb}
\usepackage[customcolors]{hf-tikz}
\usetikzlibrary{patterns}
\usetikzlibrary{matrix,decorations.pathreplacing}

\pgfkeys{tikz/mymatrixenv/.style={decoration={brace},every left delimiter/.style={xshift=8pt},every right delimiter/.style={xshift=-8pt}}}
\pgfkeys{tikz/mymatrix/.style={matrix of math nodes,nodes in empty cells,left delimiter={[},right delimiter={]},inner sep=1pt,outer sep=1.5pt,column sep=2pt,row sep=2pt,nodes={minimum width=20pt,minimum height=10pt,anchor=center,inner sep=0pt,outer sep=0pt}}}
\pgfkeys{tikz/mymatrixbrace/.style={decorate,thick}}

\begin{document}

\title{Practical estimation of high-dimensionality in entanglement experiments}

\author{Nicola D'Alessandro}
\author{Armin Tavakoli}
\affiliation{Physics Department and NanoLund, Lund University, Box 118, 22100 Lund, Sweden.}
\author{S\'ebastien Designolle}
\affiliation{Inria, ENS de Lyon, UCBL, LIP, 69342, Lyon Cedex 07, France}

\begin{abstract}
High-dimensional entanglement is a promising resource for quantum technologies, but characterizing it from available laboratory measurements remains challenging.
Here, we develop a general framework based on conditional-gradient optimization algorithms to approximate the sets of high-dimensional correlations compatible with experimental observations.
We apply the framework to assess high-dimensionality under different measurement trust-assumptions, focusing on tests of entanglement, quantum steering, and Bell nonlocality, and show that it can operate efficiently and accurately at dimensions in the double digits. Our method can be applied directly to experimentally estimated probability distributions, thus providing a versatile tool for estimating key properties of high-dimensional entanglement experiments.
The code employed in these applications is publicly accessible through the \texttt{Julia} package \href{https://nicoljno.github.io/Snoopi.jl/dev/}{\texttt{Snoopi.jl}}.

\end{abstract}

\date{\today}

\maketitle

\section{Introduction}

Entanglement is a central resource in quantum information science, enabling communication, computation, and cryptographic protocols that can surpass classical limitations.
While the most common building-block is the qubit, in recent years, much research activity has been focused on the study of higher-dimensional systems.
High-dimensional entanglement is not only relevant to many physical platform but it can also reveal stronger forms of quantum correlations \cite{CGLMP}, which pave the way for improved noise and loss tolerance in quantum communication protocols \cite{Gisin2002}.
It has led to considerable interest in the generation, control and certification of high-dimensional entanglement \cite{Erhard2020, Malik2026}.

In bipartite systems, entanglement dimensionality is quantified by the Schmidt number \cite{Terhal2000}.
Its characterization from experimentally observed statistics depends on the information available about the measurement devices.
When both parties' measurements are trusted, entanglement can be characterized within a fully specified measurement model.
Relaxing this requirement to trust only one side of the experiment, gives the setting of quantum steering \cite{QuantumSteering}, while in the Bell scenario no assumptions are made about the inner workings of the measurement devices \cite{BellNonlocality}.
Across these settings, a question central to experimental tests of dimensionality (see, e.g., \cite{Zeilinger2014, fickler2014interface, erhard2018experimental, Bavaresco2017MeasurementsIT, HerreraValencia2020highdimensional, XiaoMin2021, goel2024inverse}) is how to estimate the Schmidt number using only the data obtained from available laboratory measurements.

Even with trusted measurement devices, generally applicable criteria commonly rely on very specific sets of measurements \cite{Bavaresco2017MeasurementsIT, Morelli2023, Goel2026} that are not always available in experiment.
Computational approaches can analyse arbitrary measurement data, but they are usually associated with expensive semidefinite programming relaxations~\cite{TavakoliSDP} that become unpractical already for quite small dimensions and Schmidt numbers \cite{Weilenmann2020, Cobucci2024, DAlessandro2026}.
This contrasts state-of-the-art experimental capabilities, which nowadays reach significantly higher dimensions.
This gap becomes larger when the Schmidt number is certified in steering scenarios or Bell scenarios.
In steering scenarios, available analytical criteria are even more limited \cite{SebastienHighDimSteering, Designolle2026} and semidefinite programming methods yet more expensive to compute \cite{DeGois2023, Dalessandro2025}, typically remaining limited to the few lowest dimensions and only a small number of measurement settings.
In the Bell scenario, focus has typically been on very specific dimension witnesses~\cite{Brunner2008, Cong2017, Miao2026} while even the most practical computational methods have remained largely limited to proof-of-principle case studies \cite{Navascues2014, NavascuesVertesi2015, Pauwels2022}.

The main challenge here stems not only from the fact that the physical dimension is large, but also from the goal of certifying genuinely high-dimensional entanglement.
Tests for basic entanglement, steering and Bell nonlocality (without genuine high-dimensionality) do to a lesser extent suffer from the above limitations \cite{Araujo2020, Ohst2024}.
An algorithmic framework that has been used for this purpose is the one of conditional gradient (CG) methods, also known as Frank–Wolfe (FW) algorithms \cite{braun2025conditional}.
These have provided efficient tools for Bell tests \cite{designolle2023improved}, entanglement tests \cite{liu2025unified} and quantum key distribution \cite{Winick2018reliablenumerical}, where the entanglement dimension plays no role.

In this work, we develop a toolbox of CG-based methods for analyzing Schmidt numbers based on any available data in tests of entanglement, steering, and Bell nonlocality.
It enables not only versatility but also reasonable numerical efficiency, significantly surpassing the practicality limits of standard SemiDefinite Programming (SDP) based methods, and sometimes comfortably handling several dozens of dimensions.
This can readily be applied to estimating entanglement dimensionality in experiments.
The method is limited to providing such an estimation, because it explores the set of quantum correlations from its interior and can therefore not provide a certificate for the Schmidt number.
However, through many case studies, we show that it often performs well in practice.
Our main focus is on fully trusted devices, namely, standard Schmidt number detection.
This is both the most common setting in the field and the setting in which our computational gains are most significant, allowing us to test Schmidt numbers as high as $50$ in less than $1.5$ hours of computation.
We further show how the same framework extends naturally to testing the Schmidt number in steering and Bell nonlocality, requiring only minor modifications to accommodate the constraints of each scenario.
Here, we demonstrate the method for Schmidt numbers up to $15$ in steering and $8$ in nonlocality.

Importantly, most theoretical methods for analyzing quantum correlations address probability distributions, whereas realistic experiments always approximate probabilities from measured relative frequencies.
We show how our method can be used to fit observed relative frequencies with the nearest probability distribution compatible with quantum theory.
This provides a direct route to applying our methods to experimental data.

The remainder of this paper is structured as follows.
In \cref{sec:preliminaries}, we introduce the three bipartite scenarios studied and the measurement assumptions that characterize them.
In \cref{sec:method}, we present the conditional gradient framework and show how to adapt it to our case studies.
We then apply this method to test if given correlations are compatible with a given Schmidt number bound in the entanglement, steering, and Bell nonlocality scenarios, \cref{sec:high_dim_ent,sec:high_dim_steer,sec:high_dim_bell}, respectively.
In \cref{sec:discussion} we discuss applications to experimental data, extensions to multipartite settings and directions for future work.

\section{Preliminaries}\label{sec:preliminaries}

Consider an experiment in which a source distributes an unknown quantum state $\rho_{\mathrm{AB}}$ on $\mathcal{H}_\mathrm{A}\otimes \mathcal{H}_\mathrm{B}$ to two distant parties, Alice and Bob.
Each party randomly draws an input $x\in\{1,\dots,n_A\}$ (resp., $y\in\{1,\dots,n_B\}$) and performs a corresponding positive operator-valued measure (POVM), $\{A_{a|x}\}_a$ (resp., $\{B_{b|y}\}_b$), obtaining outcomes $a$ (resp., $b$).
Each POVM consists of positive operators summing to the identity.
Once the experiment is repeated over many rounds, the relevant correlations are described by the conditional probability distribution $p(a,b|x,y)$ that we collect in the probability vector $\boldsymbol{p}=\{p(a,b|x,y)\}_{a,b,x,y}$.

Our aim is to estimate whether $\boldsymbol{p}$ is compatible with a given physical model.
Once we have selected the physical property of our interest, we let $\mathcal{P}$ denote the set of input-output correlations that said property can generate.
Thus, our task becomes to answer whether or not $\boldsymbol{p}\in\mathcal{P}$.
Important and well-studied examples of $\mathcal{P}$ are to consider correlations obtained from genuinely high-dimensional notions of entanglement, steering, and Bell nonlocality.

Those three models impose the same bound on entanglement dimensionality but differ in which measurement devices are characterized.
Throughout, the presence of shared classical randomness in the source is left implicit, as its role can always be encoded in the quantum state distributed between the two parties.

\subsection{High-dimensional entanglement}

In the entanglement scenario, Alice's and Bob's POVMs are known and fixed operators acting on specified local Hilbert spaces of dimension $d_\mathrm{A}$ and $d_\mathrm{B}$.
The observers' goal is to find how many degrees of freedom of $\rho_{\mathrm{AB}}$ are entangled.
This is quantified by the Schmidt number (SN) of the state, formally defined as the smallest integer $r$, such that $\rho_{\mathrm{AB}}$ can be decomposed into pure states of Schmidt rank at most $r$.
Namely,
\begin{align}\nonumber
	r(\rho_\text{AB})\equiv \min_{\{q_i\},\{\psi_i\}} \Big\{&r_\text{max}: \quad \rho_\text{AB}=\sum_i q_i \ketbra{\psi_i}\\\label{eq:SN}
	&\text{and} \quad r_\text{max}=\max_i \rank(\psi_i^\text{A})\Big\} \ ,
\end{align}
where $q_i$ is a probability distribution and $\psi_i^\text{A}=\tr_\mathrm{B}(\ketbra{\psi_i})$.
In what follows, we denote by $SN(r)$ the set of states with SN at most $r$.

While the shared state density matrix can be recovered through tomography, this can be demanding in high dimensions.
Moreover, the measurements accessible within a given platform and experimental setup may be limited.
We therefore ask whether a state $\rho_{\mathrm{AB}}\in SN(r)$ can reproduce the observed probabilities under Alice's and Bob's fixed POVMs.
The compatible correlations take the form
\begin{equation}\label{eq:high_dim_entanglement}
	\begin{split}
		p(a,b|x,y)=&~\tr\left[\rho_{\mathrm{AB}}(A_{a|x}\otimes B_{b|y})\right] \\
		\text{s.t.} \quad & \rho_{\mathrm{AB}}\in SN(r).
	\end{split}
\end{equation}
We denote by $\mathcal{P}^{(r)}_{\mathcal E}$ the set of all correlations admitting a state $\rho_{\mathrm{AB}}$ satisfying \cref{eq:high_dim_entanglement}, with both parties' local POVMs fixed.

\subsection{High-dimensional steeering}

In the steering scenario, Alice's side of the experiment is left untrusted, while Bob's $d_\mathrm{B}$-dimensional Hilbert space is fully characterized.
The set of relevant correlations is therefore naturally described through the subnormalized post-measurement states received on Bob's side after Alice performs the unknown measurement $A_{a|x}$,
\begin{equation}\label{eq:steering_assemblage}
	\sigma_{a|x}=\tr_\mathrm{A}\left[\rho_{\mathrm{AB}}(A_{a|x}\otimes\openone)\right].
\end{equation}
The collection $\{\sigma_{a|x}\}_{a,x}$ is called assemblage.
Positivity of the POVMs and the shared state lead to $\sigma_{a|x}\succeq 0~\forall a,x$, while no-signaling requires $\sum_a\sigma_{a|x}=\rho_{\mathrm{B}}~\forall x$, where $\rho_{\mathrm{B}}=\tr_\mathrm{A}(\rho_{\mathrm{AB}})$.

A natural question in this scenario is whether a given assemblage can be produced using a state with bounded Schmidt number.
We formalize this as introduced in \cite{SebastienHighDimSteering}, by asking whether the assemblage in \cref{eq:steering_assemblage} can be obtained using $\rho_{\mathrm{AB}}\in SN(r)$.
If this is possible we say that the assemblage is $r$-preparable.

To test this, Bob probes the assemblage through his known POVMs.
Notably, the measurements he performs do not need to determine the assemblage uniquely.
We ask whether the observed probabilities are compatible with any $r$-preparable assemblage.
We consider
\begin{equation}
	\begin{split}
		p(a,b|x,y)=&~\tr\left[\sigma_{a|x} B_{b|y}\right] \\
		\text{s.t.} \quad &\sigma_{a|x}=\tr_\mathrm{A}\left[\rho_{\mathrm{AB}}(A_{a|x}\otimes\openone)\right],\\
		& \sum_a A_{a|x}=\openone, \quad A_{a|x}\succeq 0,\\
		& \ \rho_{\mathrm{AB}}\in SN(r),
	\end{split}
\end{equation}
and denote by $\mathcal{P}^{(r)}_{\mathcal{S}}$ the corresponding set of correlations, obtainable by performing the fixed measurements $B_{b|y}$ onto the $r$-preparable assemblage $\sigma_{a|x}$.

\subsection{High-dimensional Bell nonlocality}

In the Bell scenario, neither party's measurement device is characterized.
The relevant objective is therefore the observed probability distribution itself.
We ask whether these correlations can be produced by performing on both sides arbitrary local measurements on a shared state $\rho_{\mathrm{AB}}\in SN(r)$ and define accordingly
\begin{equation}
	\begin{split}
		p(a,b|x,y)=~&\tr\left[\rho_{\mathrm{AB}}(A_{a|x}\otimes B_{b|y})\right] \\
		\text{s.t.} \quad & \sum_a A_{a|x}=\openone, \quad A_{a|x}\succeq 0\quad\forall a,x\\
		& \sum_b B_{b|y}=\openone, \quad B_{b|y}\succeq 0\quad\forall b,y\\
		& \ \rho_{\mathrm{AB}}\in SN(r).
	\end{split}
\end{equation}
We denote by $\mathcal{P}^{(r)}_{\mathcal B}$ the set of probability distributions compatible with uncharacterized local measurements onto the shared state $\rho_{\mathrm{AB}}$.

\subsection{Unified formulation}

The three scenarios above share the same Schmidt number constraint and differ only in the measurement assumption $\mathcal{M}\in\{\mathcal{E}, \mathcal{S}, \mathcal{B}\}$.
We denote by $\mathfrak{M}_\mathcal{M}$ the corresponding set of admissible POVMs.
In detail, all POVMs in $\mathfrak{M}_\mathcal{E}$ are fixed, only Bob's are fixed in $\mathfrak{M}_\mathcal{S}$, and both are unknown variables in $\mathfrak{M}_\mathcal{B}$.
Under all assumptions, every measurement collection must satisfy the POVM constraints.
Our common task then becomes to determine whether the probability distribution $\boldsymbol{p}$ can be realized by measuring a state $\rho_{\mathrm{AB}}\in SN(r)$ using $\left\lbrace\{A_{a|x}\}_{a,x}, \{B_{b|y}\}_{b,y}\right\rbrace\in\mathfrak{M}_\mathcal{M}$.

Importantly, the corresponding set of probabilities $\mathcal{P}^{(r)}_{\mathcal M}$ is convex for all the measurement assumptions considered.
To see this, we make the allowed shared randomness explicit through the random variable $\lambda$, distributed according to probabilities $\pi_\lambda$.
The compatible correlations take the form
\begin{equation}\label{eq:prob_general}
	\begin{split}
		p(a,b|x,y)&=\sum_\lambda\pi_\lambda\tr\left[\rho_{\mathrm{AB}}^\lambda\left(A^\lambda_{a|x}\otimes B^\lambda_{b|y}\right)\right],\\
		\mathrm{s.t.}&\quad \left\lbrace\{A^\lambda_{a|x}\}_{a,x}, \{B^\lambda_{b|y}\}_{b,y}\right\rbrace\in\mathfrak{M}_\mathcal{M},\\
		&\quad\rho_{\mathrm{AB}}^\lambda\in SN(r)\quad\forall\lambda,
	\end{split}
\end{equation}
where $\pi_\lambda$ is a valid probability distribution, i.e., $\pi_\lambda\geq 0~\forall\lambda$ and $\sum_\lambda\pi_\lambda=1$.
Since the set of states with bounded Schmidt number is convex, and the measurement assumptions remain unchanged, $\mathcal{P}^{(r)}_{\mathcal M}$ is convex.
This property is essential for the CG algorithms described below.

\section{Method}\label{sec:method}

In this section, we provide an overview of the optimization methods used to test membership.
We begin in \cref{sec:cg} by introducing the general framework of conditional gradient methods.
Next, in \cref{sec:lmo_main}, we show how to adapt the problem-specific components of the algorithm to the correlations sets defined above.
Finally, in \cref{sec:convergence}, we illustrate the criterion used to assess convergence.

\subsection{Conditional gradient framework}\label{sec:cg}

We reformulate the question of assessing membership as an optimization problem by considering an objective function $f_{\boldsymbol{p}}(\boldsymbol{q})$ that measures the discrepancy between the given probability distribution, $\boldsymbol{p}$, and a candidate $\boldsymbol{q}\in\mathcal{P}_\mathcal{M}^{(r)}$.
We aim to find the feasible point closest to the input probability or, equivalently, to minimize the discrepancy between the two,
\begin{equation}\label{eq:methodology_1_prob}
	d^{(r)}_{\mathcal{M}}(\boldsymbol{p})=\min\limits_{\boldsymbol{q}\in\mathcal{P}_\mathcal{M}^{(r)}} f_{\boldsymbol{p}}(\boldsymbol{q}).
\end{equation}
If $d^{(r)}_{\mathcal{M}}(\boldsymbol{p})=0$, we obtain a positive answer for the decision problem, otherwise the assumptions made are not sufficient to explain the data obtained in the experiment.
Throughout this work, we take $f_{\boldsymbol{p}}$ to be, up to a $1/2$ factor, the squared Euclidean distance,
\begin{equation}\label{eq:methodology_euclidean_distance_prob}
	f_{\boldsymbol{p}}(\boldsymbol{q})=\frac{1}{2}\norm{\boldsymbol{p}-\boldsymbol{q}}^2_2.
\end{equation}
Note that this is only a convenient choice but the framework below only requires $f$ to be convex and differentiable, and it applies unchanged to other choices.
Solving \cref{eq:methodology_1_prob} then amounts to computing the Euclidean projection of $\boldsymbol{p}$ onto $\mathcal{P}_\mathcal{M}^{(r)}$.
Even in the fully characterized scenario, the cost of this operation rapidly increases with the underlying dimension.
Furthermore, the addition of physical constraints rapidly increases the problem's complexity.
For this reason, in recent years, algorithms capable of approximating this problem have gained particular interest.
A particularly relevant instance is represented by Frank-Wolfe or conditional gradient (CG) algorithms \cite{braun2025conditional}.

The basic procedure for solving \cref{eq:methodology_1_prob}, commonly referred to as vanilla Frank-Wolfe, reads:
\begin{algorithm}[H]
	\caption{Vanilla Frank-Wolfe algorithm}
	\label{alg:methodology_prob}
	\begin{algorithmic}[1]
		\Input{$\boldsymbol{q}_0\in\mathcal{P}_\mathcal{M}^{(r)}$; $\boldsymbol{p}$, objective function $f_{\boldsymbol{p}}$}
		\Output{Iterates $\boldsymbol{q}_1, \dots \in\mathcal{P}_\mathcal{M}^{(r)}$}
		\For{t=0 \textbf{to }\dots}\\
		\quad $\boldsymbol{s}_t=\arg\min_{\boldsymbol{s}\in\mathcal{P}_\mathcal{M}^{(r)}}\expect{\nabla f_{\boldsymbol{p}}(\boldsymbol{q}_t), \boldsymbol{s}}$\\
		\quad $\boldsymbol{q}_{t+1}\leftarrow \boldsymbol{q}_t+\gamma_t(\boldsymbol{s}_t-\boldsymbol{q}_t) $
		\EndFor .
	\end{algorithmic}
\end{algorithm}
At each iteration, the algorithm finds the point $\boldsymbol s_t$ best aligned with the direction given by the negative gradient of the discrepancy between the current iterate $\boldsymbol{q}_t$ and the target $\boldsymbol{p}$.
Choosing a step size $\gamma_t\in[0,1]$ makes the next iterate a convex combination of $\boldsymbol q_t$ and $\boldsymbol s_t$.
In practice, $\gamma_t$ may be set by a predefined schedule or by line search but, since this choice does not affect the oracle structure we wish to emphasize, we leave it unspecified.
Since $\mathcal{P}_\mathcal{M}^{(r)}$ is convex and the initial iterate lies inside the set, all subsequent iterates remain feasible, without requiring projection onto $\mathcal{P}_\mathcal{M}^{(r)}$.

Moreover, each iteration requires only two problem-dependent ingredients: the local first-order behavior of the objective at $\boldsymbol{q}_t$, namely, its value and gradient, and the feasible point that minimizes the resulting linear approximation over $\mathcal{P}_\mathcal{M}^{(r)}$.
The method thus splits cleanly into two tasks, evaluating first-order information about the objective and minimizing a linear functional over the model set $\mathcal{P}_\mathcal{M}^{(r)}$, each handled by a dedicated oracle.

The first-order oracle returns, at the current iterate $\boldsymbol{q}_t$, the value $f_{\boldsymbol{p}}(\boldsymbol{q}_t)$ and the gradient $\nabla f_{\boldsymbol{p}}(\boldsymbol{q}_t)$, which for our choice of distance measure is $\nabla f_{\boldsymbol{p}}(\boldsymbol{q}_t)=\boldsymbol{q}_t-\boldsymbol{p}$, motivating the 1/2 factor in \cref{eq:methodology_euclidean_distance_prob}.
The linear minimization oracle (LMO) returns a minimizer of the linear approximation of $f$ around the current iterate, constrained on $\mathcal{P}_\mathcal{M}^{(r)}$,
\begin{equation}\label{eq:methodology_lmo_prob}
	\boldsymbol{s}_t=\arg\min_{\boldsymbol{s}\in\mathcal{P}_\mathcal{M}^{(r)}}\expect{\nabla f_{\boldsymbol{p}}(\boldsymbol{q}_t), \boldsymbol{s}}.
\end{equation}
Unlike the first-order oracle, the LMO depends on the specific set $\mathcal{P}_\mathcal{M}^{(r)}$.
The practical utility of \cref{alg:methodology_prob} hinges on how efficiently and accurately the LMO can be computed.
Indeed, an inefficient LMO can render the computational cost of the algorithm impractical, whereas insufficient accuracy can propagate across iterates, ultimately compromising the accuracy at convergence.
Deriving an efficient and accurate LMO for each scenario of interest therefore represents the problem-dependent task of the algorithm.
We address this below.

\subsection{Linear minimization oracle}\label{sec:lmo_main}

The LMO in \cref{eq:methodology_lmo_prob} admits a common physical reformulation across the three measurement scenarios under scrutiny.
In this section, we present the resulting formulation and refer to \cref{app:A} for its full derivation.

Let $\boldsymbol{c}=\nabla f_{\boldsymbol{p}}(\boldsymbol{q}_t)$, with elements $c_{abxy}$.
The LMO can be written as
\begin{equation}\label{eq:lmo_v}
	\min_{\boldsymbol{s}\in\mathcal{P}_\mathcal{M}^{(r)}} \expect{\boldsymbol{c}, \boldsymbol{s}}=\min_{\boldsymbol s\in \mathcal{P}_\mathcal{M}^{(r)}} \sum_{a,b,x,y}c_{abxy}s(a,b|x,y)
\end{equation}
Since the objective is linear in the probabilities, its minimum is not influenced by the presence of shared randomness and can be attained by using a pure state of Schmidt rank at most $r$.
We write this state as
\begin{equation}
	\ket{\psi}=\sum_{i,j}(LR^\dagger)_{i,j}\ket{i}\ket{j}, \quad L\in\mathbb{C}^{d_\mathrm{A}\times r}, \quad R\in\mathbb{C}^{d_\mathrm{B}\times r},
\end{equation}
Where $d_\mathrm{A}$ and $d_\mathrm{B}$ identify the (possibly uncharacterized) dimensions of Alice's and Bob's Hilbert spaces and we wrote the states $\ket{i}$ and $\ket{j}$ in the computational basis without loss of generality, since any change of basis can be embedded in $L$ and $R$.
This parametrization enforces the Schmidt-rank bound by construction.
As shown in \cref{app:A}, we can use this formulation to rewrite \cref{eq:lmo_v} as
\begin{equation}\label{eq:opt_general}
	\min_{\substack{ L, R, (A,B)\in\mathfrak{M}_\mathcal{M} \\ \tr[(L^\dagger L)(R^\dagger R)]=1}} \sum_{a,b,x,y} c_{abxy} \tr \left[ \left(L^\dagger A_{a|x}L\right) \left(R^\dagger B_{b|y}^{T}R\right) \right].
\end{equation}
Here, $(A,B)\in \mathfrak{M}_\mathcal{M}$ is shorthand for denoting measurement collections compatible with the chosen scenarios, ${\mathcal{M}=\{\mathcal{E}, \mathcal{S}, \mathcal{B}\}}$.
In trusted settings, the corresponding POVMs are fixed, whereas untrusted measurements are optimization variables.
A minimizing realization determines the probability vector returned by the oracle through
\begin{equation}
	s_t(a,b|x,y) = \tr \left[ \left(L^\dagger A_{a|x}L\right) \left(R^\dagger B_{b|y}^{T}R\right) \right].
\end{equation}
Any feasible realization yields an admissible probability vector $\boldsymbol{s}_t$, ensuring that the conditional-gradient update remains within $\mathcal{P}_{\mathcal{M}}^{(r)}$.
Since the optimization in \cref{eq:opt_general} is generally difficult to solve globally, we approximate its minimizers using heuristic procedures.
These preserve feasibility but do not guarantee global optimality of the oracle output.
The scenario-specific optimization procedures are described in \cref{sec:LMO_entanglement} ($\mathcal{M}=\mathcal{E}$), \cref{sec:LMO_steering} ($\mathcal{M}=\mathcal{S}$), and \cref{sec:LMO_Bell} ($\mathcal{M}=\mathcal{B}$).

\subsection{Convergence}\label{sec:convergence}

The first stopping criterion we use follow from the membership characterization used for separability tests in \cite{liu2025unified}.
A target distribution $\boldsymbol{p}$ lies outside the admissible set $\mathcal{P}_\mathcal{M}^{(r)}$ if and only if there exists $\boldsymbol{q}\in\mathcal{P}_{\mathcal{M}}^{(r)}$ such that
\begin{equation}
	\norm{\boldsymbol{q}-\boldsymbol{s}}_2<\norm{\boldsymbol{p}-\boldsymbol{s}}_2\quad\forall\boldsymbol{s}\in\mathcal{P}_\mathcal{M}^{(r)}.
\end{equation}
Introducing the Frank-Wolfe dual gap for the squared Euclidean distance $f_{\boldsymbol{p}}$,
\begin{equation}\label{eq:dual_gap}
	g_t=\max_{\boldsymbol{s}\in\mathcal{P}_{\mathcal{M}}^{(r)}}\left\langle\nabla f_{\boldsymbol{p}}(\boldsymbol{q}_t), \boldsymbol{q}_t-\boldsymbol{s}\right\rangle,
\end{equation}
convexity gives
\begin{equation}
	\min_{\boldsymbol{s}\in\mathcal{P}_{\mathcal{M}}^{(r)}}
	f_{\boldsymbol{p}}(\boldsymbol{s})
	\geq f_{\boldsymbol{p}}(\boldsymbol{q}_t)-g_t.
\end{equation}
Hence, $f_{\boldsymbol{p}}(\boldsymbol{q}_t)>g_t$ certifies that $\boldsymbol{p}\notin\mathcal{P}_{\mathcal{M}}^{(r)}$.

In our implementation, the LMO is solved heuristically, with no guarantee of global optimality.
Thus, a termination of the algorithm such that the inequality is satisfied is not sufficient to show that the target distribution lies outside the set.
This is a well-known problem often appearing in CG applications~\cite{designolle2023improved,liu2025unified}.
In principle, this limitation can be overcome by including a validating exact call of the LMO, or by obtaining a sufficiently tight certified lower bound on its optimal value.
A solution explored in this direction is to build a polyhedral approximation of the set of states and measures with controlled error \cite{aubrun2017alice, liu2025unified}.
Although this works well for qubits~\cite{degois2021general, cavalcanti2016general, Porto2026measurement}, the number of vertices required for such applications grows exponentially in the dimension of the targeted system making them computationally expensive~\cite{Faw21}.
In our implementation, an exact LMO is unavailable, and we do not pursue these validation procedures, whose computational overhead conflicts with our aim of providing a fast algorithm for Schmidt number analysis.
Instead, to mitigate the effect of a heuristic solution, and denoting by $\tilde{g}_t$ the gap obtained from the heuristic LMO, we terminate the algorithm whenever
\begin{equation}
	f_{\boldsymbol{p}}(\boldsymbol{q}_t)>10\tilde{g}_t \qquad\text{and}\qquad \tilde{g}_t\geq 0.
\end{equation}
The factor of ten is selected for practical reasons and makes convergence match the theoretical expectation in most cases, but does not compensate for the lack of a nonmembership certificate.

Alternatively, we terminate the algorithm when the heuristic Frank–Wolfe gap satisfies $g_t\leq\epsilon_{\mathrm{CG}}$ for a given numerical tolerance $\epsilon_{\mathrm{CG}}>0$.
Throughout this work, we set $\epsilon_{\mathrm{CG}}=10^{-8}$.
For an exact LMO and a target distribution belonging to the admissible set, termination under this condition guarantees $\norm{\boldsymbol p-\boldsymbol q_t}_2\leq\sqrt{2\epsilon_{\mathrm{CG}}}$.
This establishes a reference numerical precision of order $10^{-4}$ in the probability space.
Since our LMO is heuristic, this precision should be understood as indicative rather than guaranteed.

When the target can be approximated closely, membership can instead be certified through the geometric reconstruction procedure described in \cref{app:geometric_reconstruction}.
For a separable reference distribution $\boldsymbol{p}_0$, we approximate $\boldsymbol{p}_{\varepsilon} =(1+\varepsilon)\boldsymbol{p}-\varepsilon\boldsymbol{p}_0$, with $\varepsilon>0$, by a feasible distribution $\boldsymbol{q}\in\mathcal{P}_{\mathcal{M}}^{(r)}$.
If
\begin{equation}
	\norm{\boldsymbol{p}_{\varepsilon}-\boldsymbol{q}}_F\leq\varepsilon R_{\mathcal{M}},
\end{equation}
where $R_{\mathcal{M}}$ is such that all distributions at a distance less than $R_{\mathcal{M}}$ from $\boldsymbol{p}_0$ are certified to lie in $\mathcal{P}_{\mathcal{M}}^{(r)}$, and the correction satisfies the measurement assumptions, the reconstruction proves that $\boldsymbol{p}\in\mathcal{P}_{\mathcal{M}}^{(r)}$.

\section{High-dimensional entanglement}\label{sec:high_dim_ent}

We first consider the case in which both Alice's and Bob's measurements are characterized.
This corresponds to the measurement assumption $\mathcal{M}=\mathcal{E}$, where all POVMs are known and fixed.
For a given $r$, we ask whether the observed probabilities can be reproduced using a shared state $\rho_{\mathrm{AB}}$ whose Schmidt number is bounded by $r$, as in \cref{eq:high_dim_entanglement}.

We begin by describing the LMO used in the CG framework in these settings.
Then, we identify an analytical Schmidt number criterion that applies to arbitrary measurement bases.
Our construction significantly sharpens the original one presented in \cite{li2025high}, enabling Schmidt number certification in scenarios where the latter fails to distinguish between different values of $r$.
We then compare the improved rigorous criterion and the empirical result arising from the CG framework.

\subsection{Linear minimization oracle}\label{sec:LMO_entanglement}

In the fully characterized scenario, the measurement operators are fixed.
The minimization in \cref{eq:opt_general} then reads
\begin{equation}\label{eq:19}
	\begin{split}
		\min_{L, R} &\sum_{a,b,x,y} c_{abxy} \tr \left[ \left(L^\dagger A_{a|x}L\right) \left(R^\dagger B_{b|y}^{T}R\right) \right]\\
		\text{s.
			t.} & \quad \text{tr}\left[(L^\dagger L)(R^\dagger R)\right]=1.
		\\
	\end{split}
\end{equation}
We approach this problem heuristically by alternating between optimizations over $R$ with fixed $L$ and $L$ with $R$ fixed.
Before each optimization, we choose a representation in which the fixed factor is an isometry, so that normalization reduces to a unit Frobenius norm constraint on the remaining variable.
Starting from a random isometry $L$, we alternate between the following steps.
\begin{itemize}
	\item[1.] For a fixed $L$ satisfying $L^\dagger L=\openone_r$, we introduce ${S_{b|y}=\sum_{a,x}c_{abxy}L^\dagger A_{a|x}L}$ and define
	\begin{equation}
		\mathcal R_L(X)=\sum_{b,y}B_{b|y}^{T}XS_{b|y}.
	\end{equation}
	The optimization in \cref{eq:19} becomes
	\begin{equation}
		\min_{\tr(R^\dagger R) =1} \tr[R^\dagger \mathcal R_L(R)].
	\end{equation}
	Denoting by $\expect{X, Y}=\mathrm{tr}(X^\dagger Y)$ the Hibert-Schmidt inner product, it follows from the ciclicity of the trace and the self-adjointness of both $S_{b|y}$ and $B_{b|y}$ that $\expect{\mathcal R_L(X), Y}=\expect{X, \mathcal R_L(Y)}$.
	That is, $\mathcal R_L$ is self-adjoint.
	We can then write it in its spectral decomposition.
	Using the same basis to express $R$, it follows that the minimizer $R^*$ is a normalized eigenvector corresponding to the smallest eigenvalue of $\mathcal R_L$, written as a $d_B\times r$ matrix.
	To prepare the next step, we compute the thin QR decomposition $R^*=Q_RT_R$, where $Q_R$ is an isometry, satisfying $Q_R^\dagger Q_R=\openone$, and $T_R$ is upper triangular.
	Then, we update
	\begin{equation}
		(L,R)\leftarrow(LT_R^\dagger,Q_R).
	\end{equation}
	This preserves the coefficient matrix, since
	$LR^{*\dagger}=(LT_R^\dagger) Q_R^\dagger$, and gives $R^\dagger R=\openone_r$.
	
	\item[2.] For a fixed $R$ satisfying $R^\dagger R=\openone_r$, we introduce ${V_{a|x}=\sum_{b,y}c_{abxy}R^\dagger B_{b|y}^{T}R}$ and define
	\begin{equation}
		\mathcal L_R(X)=\sum_{a,x}A_{a|x}XV_{a|x}.
	\end{equation}
	The optimization over $L$ becomes
	\begin{equation}
		\min_{\tr(L^\dagger L) =1} \tr[L^\dagger \mathcal L_R(L)].
	\end{equation}
	As before, the minimizer $L^*$ is the eigenvector corresponding to the minimum eigenvalue of $\mathcal L_R$.
	We then compute the thin QR decomposition $L^*=Q_LT_L$ and update
	\begin{equation}
		(L,R)\leftarrow(Q_L,RT_L^\dagger).
	\end{equation}
	This again preserves the coefficient matrix and restores $L^\dagger L=\openone_r$.
\end{itemize}
Each step in this procedure can only decrease the objective value or leave it unchanged.
We repeat the two steps until the improvement falls below a chosen tolerance and retain the lowest value obtained across several random initializations.
In practical instances, performing this alternating minimization for about ten iterations is sufficient for the procedure to stop.

\subsection{Schmidt number witness for arbitrary measurement bases}

Consider that Alice can measure $m$ orthonormal bases $\{\ket{e_{a|x}}\}_{a=1}^{d}$, with $x$ indicating the basis selected, using $P_{a|x}=\ketbra{e_{a|x}}{e_{a|x}}$, and that Bob measures the transpose projectors.
Define the witness operator
\begin{equation}\label{witnessoperator}
	W=\sum_{k,l}P_{k|l}\otimes P^T_{k|l}
\end{equation}
and let $\ket{\Phi^+}=\frac{1}{\sqrt{d}}\sum_{i=1}^{d}\ket{i,i}$ be the maximally entangled state with $\Phi^+$ denoting its density operator.

The witness operator \eqref{witnessoperator} was used in~\cite{Morelli2023} to derive tight Schmidt number bounds when the considered bases are mutually unbiased.
It was then extended to arbitrary bases in~\cite{li2025high}.
However, the generalization of \cite{li2025high} is far from tight for high-dimensional systems and is also frequently trivial\footnote{We drew one million random bases in local dimension $d=3$ and $d=4$, testing Schmidt number $r=d-1$.
The bounds we obtained were non-trivial for $~2.2\%$ and $~0.08\%$ of the rounds respectively.
For $d=8$ and $r=2$, all one million trials returned a trivial Schmidt number bound.}.
Here, we note that a more accurate witness bound can be obtained through a very simple modification of the original argument.

\begin{observation}\label{theorem:1}
	Let $\{P_{a|x}\}_{a,x}$ be set of $m$ bases and define
	\begin{equation}
		\lambda_\perp(W)=\norm{(\openone-\Phi^+)W(\openone-\Phi^+)}_\infty.
	\end{equation}
	For any bipartite state $\rho_{\mathrm{AB}}$ of local dimensions $d_A=d_B=d$ and Schmidt number at most $r$,
	\begin{equation}
		\tr(\rho_{\mathrm{AB}}W)\leq \lambda_\perp+\dfrac{r}{d}(m-\lambda_\perp).
	\end{equation}
\end{observation}
See \cref{app:thm_1} for the proof.
The main computational limitation of this bound is that we must compute the largest eigenvalue of a $d^2\times d^2$ matrix.
However, this cost can be much reduced.
To this end, define the Gram matrix with rows indexed by $(k,l)$ and columns indexed by $(k',l')$,
\begin{equation}
	G_{k,k'}^{l,l'}=\braket{e_{k,l}, e_{k,l}^*}{e_{k',l'}, e_{k',l'}^*}-\dfrac{1}{d}.
\end{equation}
As shown in \cref{app:gram}, the second largest eigenvalue of $W$, namely, $\lambda_\perp(W)$, is given by
\begin{equation}
	\lambda_\perp(W) = \lambda_\text{max}\left(G\right).
\end{equation}

Since $G$ is an $md\times md$ matrix, and we typically deal with a dimension $d$ substantially larger than the number $m$ of bases, this reduces the computational cost.
In practical applications, this enables numerical computations at, for instance, dimension $d=200$ with $m=20$ measurement bases.
Here, the eigenvalue problem is reduced from a $40000\times40000$ matrix to a $4000\times4000$ matrix.
This reduces the time required for exact eigenvalue calculations to approximately $1.5~\mathrm{s}$, whereas building the Gram matrix takes $\approx14.8~\mathrm{s}$, making the latter the main bottleneck.
We note that also a fully analyical Schmidt number bound is possible, and we derive it in \cref{app:analytical}.
A comparison between the analytical bounds and the bound obtained through direct eigenvalue calculation is provided in \cref{app:comparison}.

\subsection{Results}

In order to assess the accuracy and computational reach of the CG method, we first consider a scenario for which known analytical bounds provide an exact benchmark.
Let the source produce a maximally entangled state subject to uniform noise, resulting in the isotropic state
\begin{equation}\label{eq:isotropic}
	\rho_{\mathrm{AB}}=v\Phi^++(1-v)\frac{\openone}{d^2},
\end{equation}
where $v\in[0,1]$ is the visibility.
Alice measures $m$ mutually unbiased bases, that is, rank-one projectors satisfying $\tr(P_{a|x}P_{a'|x'})=1/d$ for every pair of outcomes $a,a'$ whenever $x\neq x'$, and Bob measures the transposed projectors.
Our aim is to estimate the largest value of $v$ for which the resulting correlations can be reproduced by a state of Schmidt number at most $r$.
Below, we compare the CG estimates with the tight bounds presented in \cite{Morelli2023}.

For this, we allow for up to 1.5 hours of computation and look for the highest local dimension for which the stopping criteria of the CG approach convergence are met, when testing the highest Schmidt number, $r=d-1$, with $m=2$ bases.
This allows us to reach local dimension $d=50$, obtaining a maximum discrepancy of approximately $10^{-4}$ between the estimated and analytical critical visibilities.
Following the same procedure, we investigate larger measurement collections by choosing complete sets of MUBs in prime dimensions, $m=d+1$.
In this case, we are able to compute the critical value at $d=11$, finding a discrepancy of approximately $10^{-4}$.
These results demonstrate that the CG method can closely reproduce the analytical thresholds both at large local dimensions and with larger measurement collections.

Furthermore, the computational cost of the LMO decreases as we decrease the Schmidt number.
When $r=1$, within the same computational time limit, we reach dimension $d=60$ when measuring $m=2$ bases and $d=13$ when testing complete sets of MUBs.
Importantly, in this regime, our framework extends the toolbox introduced in \cite{liu2025unified}, allowing the direct analysis of the observed correlations.
\begin{figure}[t]
	\centering
	\includegraphics[width=0.46\textwidth]{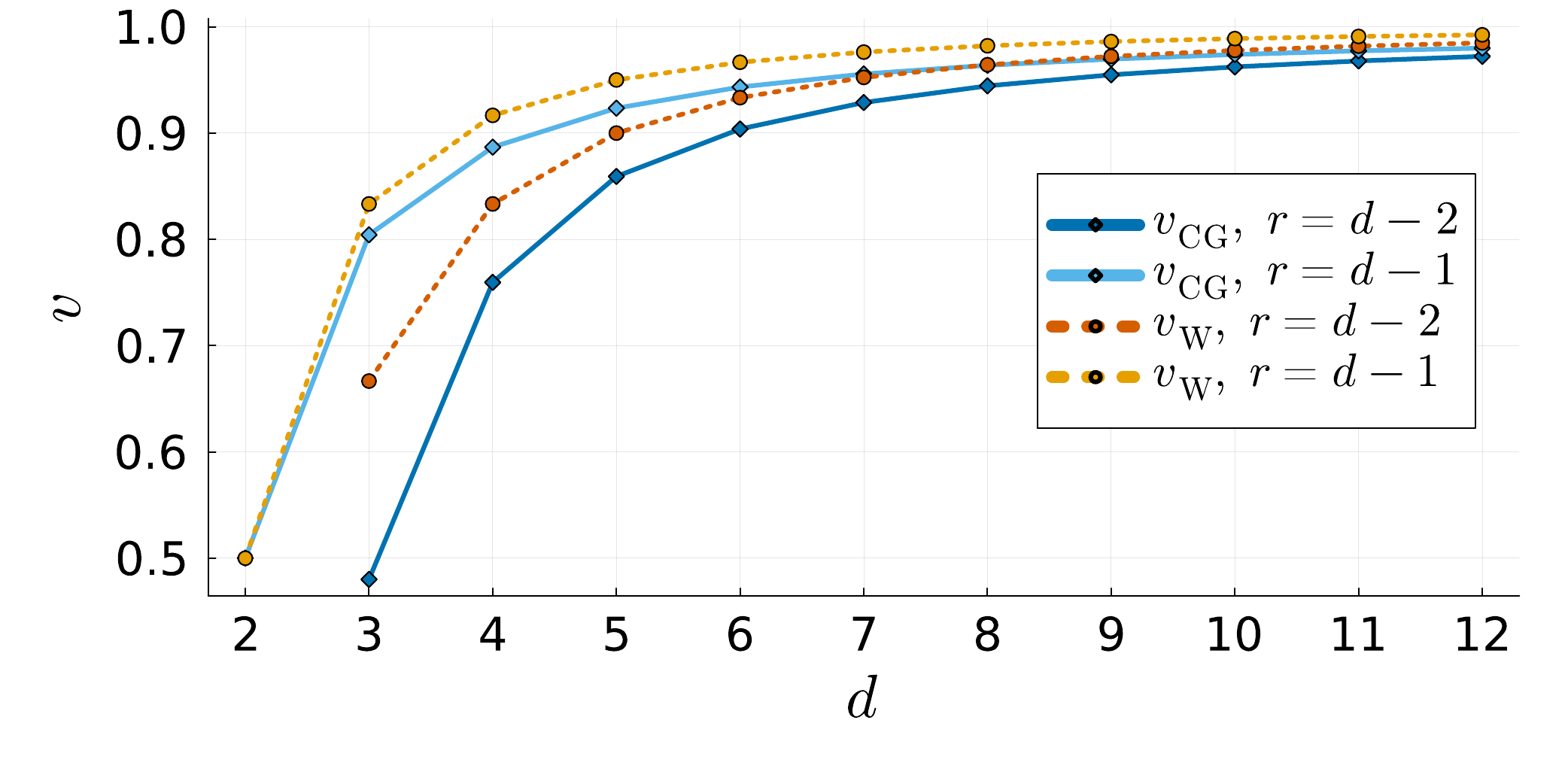}
	\caption{Critical visibility for $r$-dimensional entanglement certification when measuring the bases in \cref{eq:bases_cglmp} onto the isotropic state \cref{eq:isotropic}.
		The values $v_W$ obtained from the witness method presented in \cref{theorem:1} are shown in dashed lines.
		The heuristic values $v_{CG}$ are connected by solid lines.
		Dashed and solid lines are used only to facilitate the graph reading, as non-integer dimensions hold no meaning.
	}
	\label{fig:cglmp_entanglement}
\end{figure}
Next, we consider the measurements used in the CGLMP Bell scenario \cite{CGLMP}.
Such settings are common in Bell nonlocality experiments but it is not known how to optimally certify entanglement from them.
There, Alice measures $A_{a|x}=\ketbra{u_{a|x}}{u_{a|x}}$ and Bob $B_{b|y}=\ketbra{v_{b|y}}{v_{b|y}}$, where
\begin{equation}\label{eq:bases_cglmp}
	\begin{split}
		\ket{u_{a|x}}&=\frac{1}{\sqrt{d}}\sum_{j=0}^{d-1}\exp\left[\frac{2\mathrm{i}\pi}{d} j(a+\alpha_x)\right]\ket{j},\\
		\ket{v_{b|y}}&=\frac{1}{\sqrt{d}}\sum_{j=0}^{d-1}\exp\left[\frac{2\mathrm{i}\pi}{d} j(-b+\beta_y)\right]\ket{j},
	\end{split}
\end{equation}
with $a,b=0,\ldots,d-1$, $x,y\in\{1,2\}$, $\alpha_1=0$, $\alpha_2=1/2$, $\beta_1=1/4$, and $\beta_2=-1/4$.
Notably, Bob's measurements can be obtained from Alice's transposed measurements through the action of the same local unitary for both settings:
\begin{equation}
	B_{b|y}=UA^T_{b|y}U^\dagger, \qquad U=\sum_{j=0}^{d-1}\exp\left(\dfrac{\mathrm{i}\pi}{2d}j\right) \ketbra{j}{j}.
\end{equation}
Consequently the witness $W_B=\sum_{a,x}A_{a|x}\otimes B_{a|x}$ and $W=\sum_{a,x}A_{a|x}\otimes A^T_{a|x}$ share the same spectrum.
This allows us to apply \cref{theorem:1} to the witness directly.
Moreover, as shown in \cref{app:derivation_CGLMP}, the expectation value of $W$ can be reconstructed from the measured probabilities.
We thus evaluate the expectation $\tr(\rho_{\mathrm{AB}}W)$ for both witnesses and retain the smallest value, in order to obtain the minimum certifiable critical visibility $v_W$.
This yields a certified bound that we compare with our CG analysis of the full probability distribution.
We search for the maximum visibility $v$ such that the correlations arising from measurements onto the isotropic state in \cref{eq:isotropic} can be reproduced by a state with Schmidt number at most $r$, under the same measurement assumptions.
We focus on the two largest values of $r$ and report our findings in \cref{fig:cglmp_entanglement}.
The witness provides a certified upper bound $v_W$ whereas the CG framework leads to the empirical estimates, $v_{CG}$.
Importantly, the values coincide for $d=2$, where the witness is tight.
For $d=3$ and $r=1$, the CG value agrees with the upper bound obtained using the PPT criterion, providing an additional check for the method's accuracy.
In the remaining cases, the large gap between the bounds suggests that the witness threshold may be improved.

As mentioned in \cref{sec:convergence}, using the procedure described in \cref{app:geometric_trusted}, enables us to convert the heuristic estimates into membership certificates, yielding the certified lower bounds $v_L$.
However, obtaining $v_L\simeq v_{CG}$ requires tighter convergence tolerance than what was used for the empirical estimates, increasing computational time.
In practice, a $100$ second computation yields a certified lower bound of $v_L\approx0.9785$ in $d=12$ for $r=11$, compared with the CG estimate $v_{CG}\approx0.9799$.

\section{High-dimensional steering}\label{sec:high_dim_steer}
The second measurement assumption we consider is ${\mathcal{M}=\mathcal{S}}$, corresponding to the steering scenario, in which only Bob's device is characterized.
Given a probability vector $\mathbf{p}$, we ask if it can be realized using a shared state with Schmidt number bounded by $r$.
We allow Alice to perform arbitrary POVMs $\{A_{a|x}\}_{a,x}\succeq 0$, such that $\sum_a A_{a|x}=\openone$, whereas Bob's measurements are fixed.

Here, we deploy the CG method to investigate this membership problem.
We first describe the LMO for the steering scenario, and then compare our numerical estimates with the bounds obtained through the semidefinite relaxation introduced in \cite{Dalessandro2025}.
Our analysis extends beyond what can be reached using the SDP-based approach, complementing the existing method with an efficient empirical toolbox.

\subsection{Linear minimization oracle}

Under the steering scenario measurement assumptions, \cref{eq:opt_general} suggests an optimization over the state factors $L$ and $R$ and Alice's POVMs.
As we show in \cref{sec:LMO_steering}, the optimization can be simplified by absorbing all operators acting on Alice's space into the effective measurements $\tilde{A}_{a|x}=L^\dagger A_{a|x}L$.
This is convenient since $\tilde{A}$ is an $r\times r$ matrix, therefore avoiding any appearance of Alice's unknown dimension.
Furthermore, $L$ can be chosen to be an isometry without loss of generality, making $\{\tilde{A}_{a|x}\}_a$ a valid POVM, for each setting $x$.
The LMO therefore reduces to an alternation between the two steps:

\begin{itemize}
	\item For a fixed $R$, solve the SDP
	\begin{equation}
		\begin{split}
			\min_{\tilde{A}} &\sum_{a,b,x,y} c_{abxy} \tr \left[ \tilde{A}_{a|x} \left(R^\dagger B_{b|y}^{T}R\right) \right]\\
			\text{s.~t.} & \quad \sum_a \tilde{A}_{a|x}=\openone_r, \quad \tilde{A}_{a|x}\succeq 0\quad\forall a,x.\\
		\end{split}
	\end{equation}
	and save the minimizers $\{\tilde{A}^*_{a|x}\}_{a,x}$.
	\item Use the optimal POVM elements $\{\tilde{A}^*_{a|x}\}_{a,x}$ found at the previous step, to optimize $R$ by solving
	\begin{equation}
		\min_{\norm{R}_F = 1} \tr (R^\dagger \mathcal R(R))
	\end{equation}
	where $\mathcal{R}$ acts as
	\begin{equation}
		\mathcal{R}(X)=\sum_{a,b,x,y}c_{abxy}B_{b|y}^{T}X \tilde A^*_{a|x}.
	\end{equation}
	 This amounts to finding the minimum eigenvalue of $\mathcal{R}$ and updating $R$ using the corresponding eigenvector, written as a $d_B\times r$ matrix.
\end{itemize}

The update of $R$ remains comparatively inexpensive even in high dimensions, making the SDP the main computational bottleneck.
The examples below illustrate the practical scope and limitations of the method.

\subsection{Results}

Consider a noisy maximally entangled state as in \cref{eq:isotropic}.
Let Alice perform projections onto mutually unbiased bases and Bob use the transposed projectors.
These measurements are common in experiments, appear in analytical criteria for high-dimensional-steering \cite{SebastienHighDimSteering, designolle2022robust} and were used as a benchmark for the SDP methods discussed above.
Let $M_{a|x}$ define the projections onto $m$ mutually unbiased bases.
We consider the probability distribution
\begin{equation}\label{eq:mub_probabilities}
	p_v(a,b|x,y)=\frac{v}{d}\tr(M_{a|x}M_{b|y})+\frac{1-v}{d^2},
\end{equation}
which admits a realization where Alice measures the conjugate projectors $A_{a|x}=M_{a|x}^T$ and Bob measures $B_{b|y}=M_{b|y}$.
Using the CG framework, we estimate the largest visibility for which the resulting probability distribution can be reproduced using a state with Schmidt number at most $r$.

\begin{figure}
	\centering
	\includegraphics[width=0.46\textwidth]{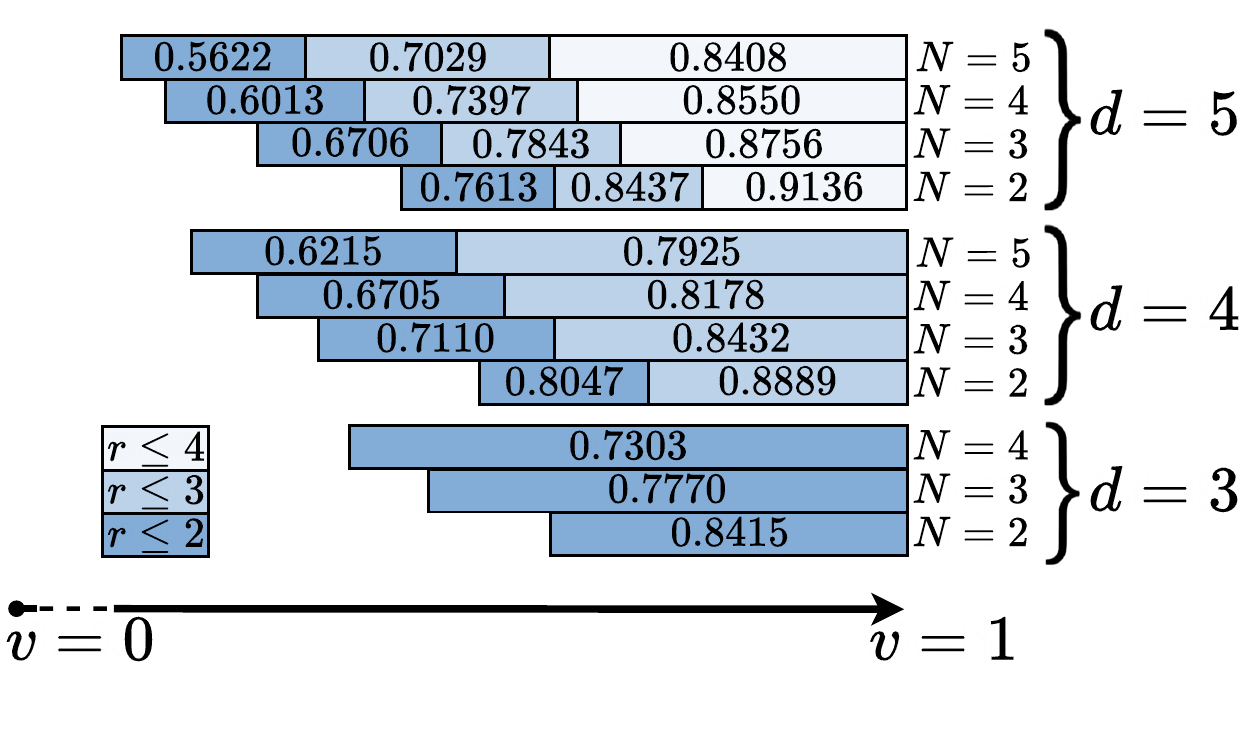}
	\caption{Empirical lower bounds on the critical visibility after which the probability distribution in \cref{eq:mub_probabilities} is expected to display genuine $r$-dimensional quantum steering.}
	\label{fig:high_dim_steering}
\end{figure}

We first compare our results with the existing literature.
We consider dimensions $d=3,4,5$ and all possible values of $r$ for different choices of $m$.
For $r=1$, enumerating Alice's deterministic outcome assignments allows the LMO to be solved globally, yielding certified steering witnesses from the CG framework, as detailed in \cref{sec:LMO_steering}.
The corresponding estimates agree with high numerical precision with the steering thresholds reported in \cite{designolle2019incompaibility}.
The empirical lower bounds for the remaining cases are displayed in \cref{fig:high_dim_steering}.
For $d=3$ and $m=2,3$ the CG estimates are remarkably close to the certified upper bounds obtained from the SDP relaxation under the assumption of projective measurements.
The discrepancy of $\approx 10^{-4}$ between the two is compatible with the dual gap used as a stopping criterion for the algorithm.
It may be interesting for the reader to notice that both results correspond to the third level of the hierarchy in~\cite{designolle2019incompaibility}.
In the remaining instances, the CG estimates lie substantially below the SDP upper bounds.
These lower thresholds correspond to higher noise resistance and make the certification of genuine high-dimensional more practical in experimental implementations.

Next, we assess the computational reach of the method under a runtime limit of $1.5$ hours.
First, we try increasing the local dimension when $m=2$, and test the largest nontrivial Schmidt number $r=d-1$.
The convergence criteria are met up to $d=16$, yielding a critical visibility of $v_{CG}\approx0.9737$.
Then, we choose a number $m$ of settings equal to the local dimension $d$.
The largest instance meeting the criteria within the time limit is $m=d=7$, for which the critical visibility obtained is $v_{CG}\approx0.8766$.
The geometric reconstruction described in \cref{app:geometric_steering}, allows us to convert the empirical estimates into certified lower bounds $v_L$.
As in the fully characterized scenario, minimizing the discrepancy between $v_L$ and $v_{CG}$ requires a tighter numerical tolerance and increases the computation time.
In practice, we apply this procedure to all instances shown in \cref{fig:high_dim_steering}, obtaining certified lower bounds with a reduction in visibility of at most $10^{-3}$.
For the two cases $d=3$ and $m=2,3$, we are able to obtain certified lower bounds $v_2\approx0.8414$ and $v_3\approx0.7769$ respectively.
This leaves a gap of only $\approx 2\cdot 10^{-4}$ between the lower bounds and the certified values retrieved assuming projective measurements, indicating that any potential advantage of non-projective measurements in the considered scenarios is extremely limited.

\section{High-dimensional Bell nonlocality}\label{sec:high_dim_bell}
The last measurement assumption considered in this work is $\mathcal{M}=\mathcal{B}$, corresponding to the fully uncharacterized scenario.
Given a probability vector $\mathbf{p}$, we ask if it can be realized using a shared state with Schmidt number bounded by $r$.
Both Alice and Bob perform arbitrary POVMs $\{A_{a|x}\}_{a,x}\succeq 0$, such that $\sum_a A_{a|x}=\openone$, and similarly for $\{B_{b|y}\}_{b,y}$.

We investigate the CG method on this setting, with the aim of improving both scalability and accuracy of numerical estimates with respect to the current state of the art.

\subsection{Linear minimization oracle}

As shown in \cref{sec:LMO_Bell}, the optimization over the shared state and both parties' measurements can be reformulated using $r\times r$ operator collections $\{\tilde{A}_{a|x}\}_{a,x}$ and $\{\tilde{B}_{b|y}\}_{b,y}$.
The operators $\tilde{A}_{a|x}$ form POVMs, while $\tilde{B}_{b|y}$ can be effectively described as an assemblage summing to the normalized state $\rho_B$ for every $y$.
Importantly, this formulation is independent of the parties' unknown local dimensions.
The optimization remains nonconvex, but becomes an SDP when either collection of operators is fixed.
We therefore solve this heuristically, by initializing random POVMs $\{\tilde{A}_{a|x}\}_{a,x}$ and alternating between the following semidefinite optimizations:
\begin{itemize}
	\item[1.] For a fixed $\{\tilde{A}_{a|x}\}_{a,x}$, solve the SDP:
	\begin{align}
		\min_{\tilde{B}} & \sum_{a,b,x,y}c_{abxy}\tr(\tilde{A}_{a|x}\tilde{B}_{b|y}) \\
		\text{s.~t.} & \quad \sum_b \tilde{B}_{b|y} = \rho_B, \quad \tilde{B}_{b|y}\succeq 0\quad\forall b,y,\quad \tr(\rho_B) = 1,\nonumber
	\end{align}
	and save the optimal operators $\{\tilde{B}^*_{b|y}\}_{b,y}$.
	\item[2.] Solve the SDP:
	\begin{equation}
		\begin{split}
			\min_{\tilde{A}} &\sum_{a,b,x,y}c_{abxy}\tr(\tilde{A}_{a|x}\tilde{B}^*_{b|y}) \\
			\text{s.~t.} & \quad \sum_a \tilde{A}_{a|x} = \openone_r, \quad \tilde{A}_{a|x}\succeq 0 \quad \forall a,x\\
		\end{split}
	\end{equation}
	and save the corresponding minimizers $\{\tilde{A}^*_{a|x}\}_{a,x}$.
\end{itemize}
We repeat these updates until the stopping criteria are met.
Compared with the steering scenario, the solution of an SDP is required in both steps of the LMO, increasing computational cost.
In practice, the running time remains manageable, while memory requirements typically limit the method's applicability.

\subsection{Results}

We consider the probability distribution obtained by measuring the shifted Fourier bases defined in \cref{eq:bases_cglmp} onto the maximally entangled state, mixed with uniform noise
\begin{equation}
	p_v(a,b|x,y)
	=v p(a,b|x,y)
	+\frac{1-v}{o_Ao_B},
\end{equation}
where $o_A$ and $o_B$ denote the two parties' outcome numbers and $p(a,b|x,y)$ is the ideal behavior.
We use the CG framework to estimate the maximum visibility $v$ for which $p_v$ can be reproduced using a state of Schmidt number at most $r$.

For $r=1$, the CGLMP inequality provides an analytical benchmark for the characterization of local correlations \cite{CGLMP}.
For dimensions $d=2,\dots, 8$, our estimates agree with the corresponding visibility thresholds up to the order $10^{-4}$ precision expected from the stopping criteria.
For $r>1$, when possible, we compare our findings with the threshold obtained from dimension-dependent bounds on the CGLMP value \cite{Brunner2008, Cai2016}.
For $d=3$ and $r=2$, the Bell inequality based threshold, $v_B$, is approximately $0.9124$, whereas we obtain $v_{CG}\approx0.8932$.
For $d=4$, the corresponding thresholds are approximately $v_B\approx0.8812$ and $v_B\approx0.9806$ for $r=2$ and $r=3$, respectively, compared with our estimates of $v_{CG}\approx0.8705$ and $v_{CG}\approx0.9393$.
Beyond those examples, the estimated thresholds in the remainder dimensions are shown in \cref{Tab:high_dim_bell}.

To clarify the computational reach of the method in this scenario, we set a runtime limit of $1.5$ hours and seek the largest dimension such that the stopping criteria are met.
We reach $d=9$ and obtain a critical visibility of $v_{CG}=0.9841$ when testing a Schmidt number of $r=8$.

We next investigate whether using multiple setting can improve the certification of high-dimensional Bell nonlocality.
For this, we consider the probability distribution arising when the two parties perform $m$ projective measurements with $d$ outcomes onto the isotropic state in \cref{eq:isotropic}.
Their projectors are defined as in \cref{eq:bases_cglmp}, with $\alpha_x=(x-1/2)/m$ and $\beta_y=y/m$.
This distribution is known to violate the chained Bell inequalities introduced in \cite{BKP}.
Here, we ask whether increasing the number of settings lowers the critical visibility associated with a given Schmidt number $r$, compared with the two-setting CGLMP benchmark.

\begin{table}[t!]
	\centering
	\begin{tabular}{|c|c|c|c|c|c|c|}
		\hline
		\diagbox{$r$}{$d$} & 3 & 4 & 5 & 6 & 7 & 8 \\ \hline
		2 & 0.8932 & 0.8705 & 0.8581 & 0.8503 & 0.8449 & 0.8427 \\ \hline
		3 & --- & 0.9393 & 0.9253 & 0.9161 & 0.9132 & 0.9137 \\ \hline
		4 & --- & --- & 0.9591 & 0.9498 & 0.9445 & 0.9338 \\ \hline
		5 & --- & --- & --- & 0.9700 & 0.9573 & 0.9609 \\ \hline
		6 & --- & --- & --- & --- & 0.9765 & 0.9727 \\ \hline
		7 & --- & --- & --- & --- & --- & 0.9810 \\ \hline
	\end{tabular}
	\caption{Lower bounds $v_{CG}$ on the largest visibility for which the noisy CGLMP behavior in dimension $d$ can be reproduced using a state of Schmidt number at most $r$.}
	\label{Tab:high_dim_bell}
\end{table}

Within the $1.5$-hour time limit, the largest distribution we could treat corresponds to measuring $6$ bases in dimension $5$, when testing $r=4$.
For this, we find an estimated visibility of $0.9353$.
This is $2.5\%$ lower than the value shown in \cref{Tab:high_dim_bell}, suggesting that improving over the CGLMP benchmark is possible.

\section{Discussion}\label{sec:discussion}

\begin{figure}
	\centering
	\includegraphics[width=0.5\textwidth]{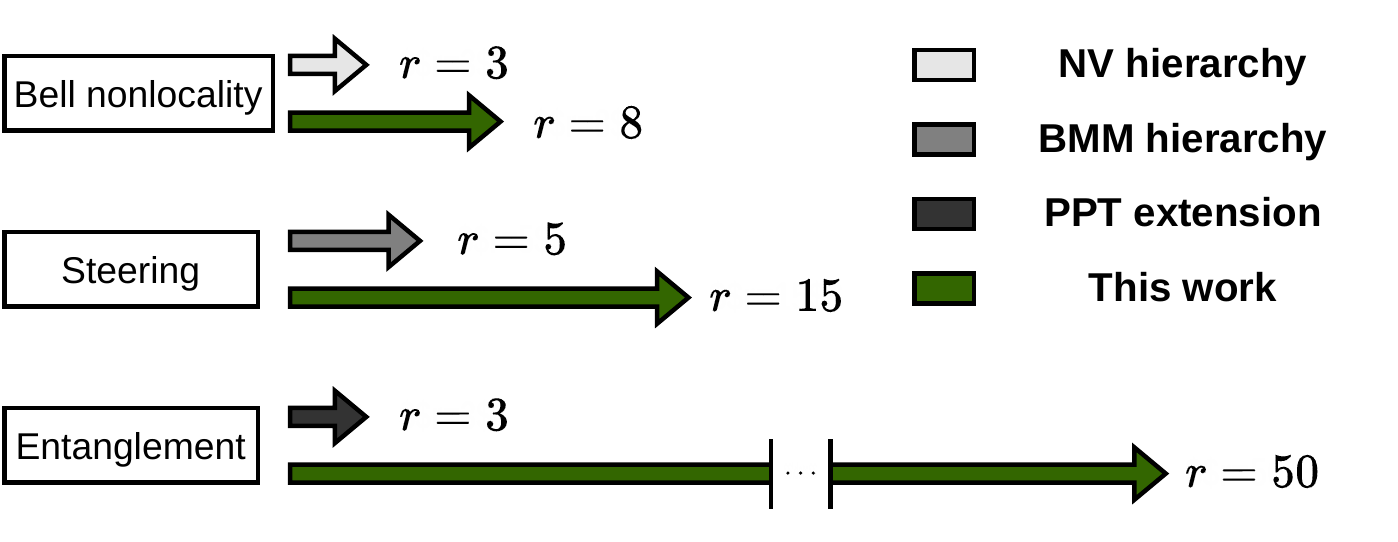}
	\caption{
		Maximum Schmidt number $r$ computationally tractable within a $1.5$-hour computational runtime in Bell nonlocality, steering and entanglement scenarios.
		We consider the probability distribution, with two inputs and $r+1$ outcomes per party, obtained performing the measurements in \cref{eq:bases_cglmp} onto the isotropic state, \cref{eq:isotropic}.
		We compare our method (bottom arrows) with numerical thresholds obtained using established semidefinite programming hierarchies (top arrows).
		Those are the hierarchy by Navascués and Vértesi (NV) for dimension-constrained Bell correlations \cite{NavascuesVertesi2015}, the block moment matrix hierarchy (BMM) for high-dimensional steering \cite{Dalessandro2025} and the positive partial transpose symmetric-extension hierarchy (PPT extension) introduced in \cite{DPS}.
		Our method yields lower bounds on the critical visibility $v$ for which a Schmidt number $r$ is admissible whereas the other methods upper bound the same quantity.
} 
	\label{fig:CG_limits}
\end{figure}

We have introduced a conditional gradient based method to approximate the set of bipartite correlations arising from states of Schmidt number at most $r$.
We applied the framework across three different measurement scenarios: entanglement, steering and Bell nonlocality.
Although the optimization is generally heuristic, our case studies reproduce known thresholds within the algorithm expected numerical accuracy.
The main advantage of our method is its computational reach.
In practical applications, and limiting computation time to $1.5$ hours, we can test compatibility with Schmidt number bounds reaching $r=50$ in the fully characterized scenario, $r=15$ in high-dimensional steering, and $r=8$ in the Bell scenario.
For each scenario, \cref{fig:CG_limits} compares the largest $r$ accessible by our method with respect to previously known outer approximations within the same time limit.
Beyond empirical estimates, we also derived analytical methods to retrieve certification of membership whenever the conditional gradient approximation is sufficiently close to the target distribution.

In the entanglement scenario, we further developed a versatile witness criterion to complement the inner numerical search.
In practice, the witness thresholds coincide with the inner point solutions only in simple cases, corresponding to projective measurements onto mutually unbiased bases, where the witness solution is optimal.
This showcases the potential of the numerical method as compared to analytical criteria.

In the steering scenario, the advance is twofold.
For ordinary steering, corresponding to $r=1$, the framework results can be certified when enumerating Alice's deterministic assignments is possible.
This yields valid steering witnesses from the conditional gradient framework.
This capability is relevant in high-dimensional experiments, where increasing the local dimension has been used to improve noise tolerance of steering \cite{Zeng2018steering, Srivastav2022}.
In this setting, our algorithm takes around ten minutes to reproduce the known steering thresholds for two mutually unbiased bases in dimension $d=40$ obtained in \cite{designolle2019incompaibility}.
For higher Schmidt numbers, the framework provides an efficient way to explore the correlations compatible with $r$-preparable assemblages.

In the Bell scenario, our framework generalizes the method introduced for the study of local models in \cite{designolle2023improved} to correlations compatible with states of bounded Schmidt number.
As constructing device independent witness of high-dimensional entanglement remains challenging, our constructive approach provides a valuable tool to help explore the structure of Schmidt number constrained correlation sets.

Beyond the examples above, the methods we have presented can be adapted to other membership problems encountered in quantum information science.
This is possible whenever the convex structure of the correlation set is preserved and an appropriate LMO can be constructed.

\subsection{Application to experimental data}

Our method provides a convenient way to estimate high-dimensional entanglement directly from experimental data, without the need to specify a witness in advance.

In experiments, however, a finite amount of data is collected, making statistical fluctuations unavoidable.
This may complicate the interpretation of the membership tests developed in this work, that are tailored to probability distributions precisely representing the set constraints.
A common approach to recover correlations compatible with the underlying physical assumptions is to project the target distribution onto the relevant set of probabilities \cite{Lin2018estimation}.

Our framework provides an alternative route to this estimation problem.
In the entanglement and steering scenario, we can choose $r$ as the largest characterized local dimension.
The algorithm then constructs a feasible approximation guaranteed to lie within the corresponding correlation set.
This provides a practical route for estimating physical distributions from experimental data.
The same procedure applies in the Bell scenario.
However, as the local Hilbert spaces dimensions are not characterized, fixing $r$ does not recover the unrestricted quantum correlation set.

\subsection{Extension to multiparttite settings}

The framework naturally extends to multipartite settings, in particular to the characterization of correlations arising from states displaying genuine high-dimensional multipartite entanglement \cite{cobucci2024gme}.
The fully trusted measurement scenario is particularly straightforward: we combine the bipartite method across all relevant cuts, thus characterizing the convex mixtures of realizations associated with different bipartitions.

A similar construction could be used to investigate high-dimensional extensions of the notion of genuine multipartite steering \cite{he2013multisteering}.
These would require additional constraints to preserve the locality of the measurements performed in each partition.
The same consideration is valid for high-dimensional nonlocality tests \cite{hu2025observation}.

The computational cost of those applications grows both with the number of bipartitions and the size of the grouped systems, limiting the practical reach of these extensions.
Examples for entanglement detection are included in the accompanying code repository \cite{HeuristicDataAnalysis}.
Future work could exploit symmetries shared by the target correlations and measurement model to reduce the computational cost.

\begin{acknowledgments}
	The authors thank Jannis Halbey and Mathieu Besançon for useful discussions.
	This work was financially supported by the Swedish Research Council under Contract No.~2023-03498, the Swedish Foundation for Strategic Research, and the Knut and Alice Wallenberg Foundation through the Wallenberg Center for Quantum Technology (WACQT).
\end{acknowledgments}

\section*{Code availability}
All code used to generate the results in this study is available at \cite{HeuristicDataAnalysis}.
The implementation relies on \href{https://nicoljno.github.io/Snoopi.jl/dev/}{\texttt{Snoopi.jl}}, a publicly accessible \texttt{Julia} package we developed to implement Schmidt number constrained conditional gradient methods.
\newline 

\bibliography{bibliography.bib}

\onecolumngrid
\appendix

\section{Derivation of the linear minimization oracles}\label{app:A}
Let $\boldsymbol{c}_t=\boldsymbol{q}_t-\boldsymbol{p}$ be the gradient vector returned by the first-order oracle, with components $\{c_{abxy}\}_{a,b,x,y}$.
Then, the minimization problem to be solved in the LMO can be expressed as
\begin{equation}\label{eq:A1}
	\min_{\boldsymbol s\in \mathcal{P}_\mathcal{M}^{(r)}} \sum_{a,b,x,y}c_{abxy}s(a,b|x,y)= \min_{\{\pi_\lambda,\rho^{(\lambda)}\in SN(r), (A^{(\lambda)},B^{(\lambda)})\in\mathfrak{M}_\mathcal{M}\}} \sum_\lambda \pi_\lambda\sum_{a,b,x,y}c_{abxy} \tr\left[ \left(A_{a|x}^{(\lambda)}\otimes B_{b|y}^{(\lambda)}\right) \rho_{\mathrm{AB}}^{(\lambda)} \right],
\end{equation}
where $SN(r)$ denotes the set of states with Schmidt number at most $r$ and where we used the notation $(A^{(\lambda)},B^{(\lambda)})\in\mathfrak{M}_\mathcal{M}$ to indicate that the measurements are taken to be compatible with the choice of $\mathcal{M}$ for each $\lambda$ and $\pi_\lambda$ is a valid probability distribution on the shared random variable.
The minimum over $\pi_\lambda$ is attained by choosing $\pi_{\lambda^*}=1$, where $\lambda^*$ labels a random variable for which the smallest objective value is obtained.
To simplify notation, we write $A_{a|x}=A_{a|x}^{(\lambda^*)}$ and $B_{b|y}=B_{b|y}^{(\lambda^*)}$.
Furthermore, any state with Schmidt number at most $r$ can be written as a convex combination of pure states with Schmidt rank at most $r$.
Applying the same argument to this decomposition, we can restrict to behaviors realizable without shared randomness and using a pure state $\ket{\psi}\in SR(r)$.
The minimum found in \cref{eq:A1} is therefore equal to
\begin{equation}\label{eq:app_argmin}
	\min_{\{\psi\in SR(r), (A,B)\in\mathfrak{M}_\mathcal M\}} \sum_{a,b,x,y}c_{abxy} \bra{\psi}A_{a|x}\otimes B_{b|y}\ket{\psi}.
\end{equation}
Before showing how the relevant minimizers can be found, we establish a reduction common to the three scenarios analyzed in the manuscript.
For this, we start by rewriting the shared state in local orthonormal bases, $\ket{\psi}=\sum_{i,j}M_{i,j}\ket{i}\ket{j}$, where $M$ is a matrix with rank at most $r$ and unit Frobenius norm.
Writing the state in terms of its coefficient matrix $M$, we have
\begin{align}
	\ket{\phi}\coloneqq(A_{a|x} \otimes B_{b|y}) \ket{\psi}
	&= \sum_{i,j} M_{ij} A\ket{i} \otimes B\ket{j} = \sum_{i,j} M_{ij} \left( \sum_k (A)_{ki}\ket{k}
 \right) \otimes \left( \sum_\ell (B)_{\ell j}\ket{\ell} \right) \\
	&= \sum_{k,\ell}\sum_{i,j} (A)_{ki} M_{ij} (B)_{\ell j} \ket{k}\ket{\ell} = \sum_{k,\ell} \left(
A M B^{T} \right)_{k\ell} \ket{k}\ket{\ell}.
\end{align}
Therefore, using $N=AMB^T$,
\begin{equation}\label{eq:app_eval}
	\bra{\psi} A \otimes B \ket{\psi} = \braket{\psi}{\phi} = \sum_{i,j,k,\ell} M_{ij}^{*} N_{k\ell} \braket{i}{k} \braket{j}{\ell} = \sum_{i,j} M_{ij}^{*}N_{ij} = \tr\left(M^\dagger N\right).
\end{equation}
A matrix has rank at most $r$ if and only if it factors through an $r$-dimensional space.
Therefore, $M$ takes the form $M=LR^\dagger$, for some $L\in\mathbb{C}^{d_A\times r}$ and $R\in\mathbb{C}^{d_B\times r}$.
Here, $d_A$ and $d_B$ denote the local dimension of Alice's and Bob's Hilbert spaces, which may be fixed or unrestricted depending on $\mathcal{M}$.
From normalization, it follows that $\tr[(L^\dagger L)(R^\dagger R)]=\tr(M^\dagger M)=1$.
Hence, the problem in \cref{eq:app_argmin} is equivalent to
\begin{equation}\label{eq:A7}
	\begin{split}
		\min_{\{M, (A,B)\in\mathfrak{M}_\mathcal{M}\}} \sum_{a,b,x,y}
		c_{abxy} \tr \left[ M^\dagger A_{a|x} M B_{b|y}^{T} \right] &=
		\min_{\{L, R, (A,B)\in\mathfrak{M}_\mathcal{M}\}} \sum_{a,b,x,y} c_{abxy} \tr \left[ R L^\dagger A_{a|x} L R^\dagger B_{b|y}^{T} \right] \\
		&= \min_{\{L, R, (A,B)\in\mathfrak{M}_\mathcal{M}\}} \sum_{a,b,x,y} c_{abxy} \tr \left[ \left(L^\dagger A_{a|x}L\right) \left(R^\dagger B_{b|y}^{T}R\right) \right],
	\end{split}
\end{equation}
where the minimization over $M$ is subject to $\operatorname{rank}(M)\leq r$ and $\tr(M^\dagger M)=1$, while the minimizations over $L,R$ are subject to $\tr[(L^\dagger L)(R^\dagger R)]=1$.
The main gain of this formulation is that the rank constraint disappears, but is enforced directly by construction.
The main issue remaining is that the normalization, $\tr[(L^\dagger L)(R^\dagger R)]=1$, is biquadratic (quadratic in both $L$ and $R$).

In the next sections, we show how to circumnavigate the problem, resorting to approximate algorithms to quickly compute the minimizers of \cref{eq:A7} in the steering (\cref{sec:LMO_steering}), and Bell-nonlocal (\cref{sec:LMO_Bell}) settings, while referring to the main text for the fully characterized scenario.

\subsection{LMO for high-dimensional steering detection}\label{sec:LMO_steering}

In the steering scenario, only Bob's side of the experiment is characterized.
The minimization in \cref{eq:A7} then reduces to:
\begin{equation}\label{eq:A15}
	\begin{split}
		\min_{L, R, A} &\sum_{a,b,x,y} c_{abxy} \tr \left[ \left(L^\dagger A_{a|x}L\right) \left(R^\dagger B_{b|y}^{T}R\right) \right]\\
		\text{s.~t.} & \quad \text{tr}\left[(L^\dagger L)(R^\dagger R)\right]=1,\\
		& \quad \sum_a A_{a|x}=\openone, \quad A_{a|x}\succeq 0\quad\forall a,x.\\
	\end{split}
\end{equation}
Since Alice's Hilbert space is not characterized, it may look like a heuristic alternating optimization over Alice's measurements, $L$, and $R$ is not available.
A finite-dimensional optimization for Alice's variables is however possible.
To this end, we consider $\sum_a L^\dagger A_{a|x}L = L^\dagger L = G$, and define the operators $\tilde{A}_{a|x}=G^{-1/2}L^\dagger A_{a|x}L G^{-1/2}$ and $\tilde{R}=RG^{1/2}$.
Here and below, inverse powers of $G$ are taken on its support.
If $G$ is singular, complete each $\{\tilde{A}_{a|x}\}_a$ to a POVM on $\mathbb C^r$ by adding the projector onto $\ker G$ to one outcome; this does not affect the objective.
Notably, this transformation preserves the objective in \cref{eq:A15} since
\begin{equation}
	\tr\left(\tilde{A}_{a|x}\tilde{R}^\dagger B_{b|y}^T\tilde{R}\right) = \tr\left(G^{-1/2}L^\dagger A_{a|x}L G^{-1/2}G^{1/2}R^\dagger B_{b|y}^TRG^{1/2}\right)=\tr \left[ \left(L^\dagger A_{a|x}L\right) \left(R^\dagger B_{b|y}^{T}R\right) \right].
\end{equation}
In this reformulation, $\{\tilde{A}_{a|x}\}_a$ is a valid POVM for every $x$.
Dropping the tilde on $\tilde{R}$ to simplify notation, \cref{eq:A15} reduces to
\begin{equation}\label{eq:A16}
	\begin{split}
		\min_{R, \tilde{A}} &\sum_{a,b,x,y} c_{abxy} \tr \left[ \tilde{A}_{a|x} \left(R^\dagger B_{b|y}^{T}R\right) \right]\\
		\text{s.~t.} & \quad \text{tr}(R^\dagger R)=1; \\
		& \quad \sum_a \tilde{A}_{a|x}=\openone_r, \quad \tilde{A}_{a|x}\succeq 0\quad\forall a,x.\\
	\end{split}
\end{equation}
This problem can then be solved heuristically by alternating between an SDP optimization step for $\{\tilde{A}_{a|x}\}_{a,x}$ and solving an eigenvalue problem for $R$.
More precisely, starting from $R$ satisfying $\tr(R^\dagger R)=1$, we alternate the following steps:
\begin{itemize}
	\item[1.] For a fixed $R$, compute the SDP
	\begin{equation}
			\begin{split}
				\min_{\tilde{A}} &\sum_{a,b,x,y} c_{abxy} \tr \left[ \tilde{A}_{a|x} \left(R^\dagger B_{b|y}^{T}R\right) \right]\\
				\text{s.~t.} & \quad \sum_a \tilde{A}_{a|x}=\openone_r, \quad \tilde{A}_{a|x}\succeq 0\quad\forall a,x.\\
			\end{split}
	\end{equation}
	and save the minimizer $\tilde{A}^*_{a|x}$.
	\item[2.] Use the optimal POVM $\tilde{A}^*_{a|x}$ found in the previous step in order to define
	\begin{equation}
		S_{b|y}=\sum_{a,x}c_{abxy}\tilde{A}^*_{a|x} \qquad\text{and}\qquad \mathcal R(X)=\sum_{b,y}B_{b|y}^{T}XS_{b|y}.
	\end{equation}
	The optimization in \cref{eq:A15} becomes
	\begin{equation}
		\min_{\tr(R^\dagger R) = 1} \tr \left[R^\dagger \mathcal R(R)\right] = \lambda_{\min}(\mathcal R).
	\end{equation}
	Save the minimizer $R^*$, that is, the eigenvector corresponding to the smallest eigenvalue of $\mathcal R$, written as a $d_B\times r$ matrix.
\end{itemize}
Also in this scenario, we repeat the two steps until improvement falls below a chosen tolerance and make use of multiple random initializations for increased stability.
Notably, an SDP featuring Hermitian positive semidefinite variables of size $r\times r$ appears in the LMO formulation.
This leads to worse scalability with respect to the fully characterized scenario, in particular when $r\sim d_B$.

When $r=1$, the effective POVM elements $\tilde{A}_{a|x}$ are nonnegative scalars satisfying $\sum_a\tilde{A}_{a|x}=1$ for every $x$.
They therefore define conditional probability distributions $p(a|x)$.
The set of all such variables defines a polytope whose vertices are represented by deterministic assignments of each input $x$ to an output $a_x$, denoted $\delta_{a,a_x}$.
For $n_A$ inputs and $o_A$ outputs per input, there are $o_A^{n_A}$ such assignments.
Since the optimization is linear in Alice's variables, the optimum can always be obtained at one of these vertices.
We therefore rewrite \cref{eq:A16} as
\begin{equation}\label{eq:A18}
	\begin{split}
		\min_{a_x, R} &\sum_{a,b,x,y} c_{abxy} \tr \left[ \delta_{a,a_x} \left(R^\dagger B_{b|y}^{T}R\right) \right]\\
		\text{s.~t.} & \quad \text{tr}(R^\dagger R)=1.\\
	\end{split}
\end{equation}
This formulation is convenient since it allow us to solve the optimization exactly.
Indeed, for each assignment, the optimum over $R$ can be found evaluating the minimum eigenvalue of the operator $O_{a_x}=\sum_{a,b,x,y}c_{abxy}\delta_{a,a_x}B_{b|y}^T$ and the LMO reduces to $\min_{a_x}\lambda_{\min}(O_{a_x})$, with $\lambda_{\min}(X)$ indicating the smallest eigenvalue of the operator $X$.
Since the number of assignments grows exponentially in $n_A$, explicit enumeration may become impractical.
In those cases, we resort again to the heuristic optimization by alternating optimizations over Alice's strategies and Bob's states.

\subsection{LMO for high-dimensional Bell nonlocality detection}\label{sec:LMO_Bell}

In the Bell scenario, neither Alice's nor Bob's side of the experiment is characterized.
The minimization problem solved in the LMO then reads
\begin{equation}\label{eq:A21}
	\begin{split}
		\min_{L, R, A, B} &\sum_{a,b,x,y} c_{abxy} \tr \left[ \left(L^\dagger A_{a|x}L\right) \left(R^\dagger B_{b|y}^{T}R\right) \right]\\
		\text{s~ t.} & \quad \text{tr}\left[(L^\dagger L)(R^\dagger R)\right]=1, \\
		& \quad \sum_a A_{a|x}=\openone, \quad A_{a|x}\succeq 0\quad\forall a,x.\\
		& \quad \sum_b B_{b|y}=\openone, \quad B_{b|y}\succeq 0\quad\forall b,y.\\
	\end{split}
\end{equation}
To simplify the problem, we follow the steps used in the previous section and consider $G = L^\dagger L$ to define the operators $\tilde{A}_{a|x}=G^{-1/2}L^\dagger A_{a|x}L G^{-1/2}$ and $\tilde{B}_{b|y}=G^{1/2}R^\dagger B_{b|y}^T RG^{1/2}$.
Now while the new variables on Alice's side form POVMs, the same does not hold for the operators acting on Bob's subspace.
Indeed
\begin{equation}
	\sum_b \tilde{B}_{b|y} = \sum_b G^{1/2}R^\dagger B_{b|y}^T RG^{1/2} = G^{1/2}R^\dagger RG^{1/2} = \rho_B, \quad \forall y,
\end{equation}
where $\rho_B\succeq 0$ and $\tr(\rho_B)=\tr\left[(L^\dagger L)(R^\dagger R)\right]=1$.
Using this, \cref{eq:A21} reads
\begin{equation}
	\begin{split}
		\min_{\tilde{A}, \tilde{B}} &\sum_{a,b,x,y}c_{abxy}\tr(\tilde{A}_{a|x}\tilde{B}_{b|y}) \\
		\text{s.~t.} & \quad \sum_a \tilde{A}_{a|x}=\openone_r, \quad \tilde{A}_{a|x}\succeq 0\quad\forall a,x,\\
		& \quad \sum_b \tilde{B}_{b|y} = \rho_B, \quad \tilde{B}_{b|y}\succeq 0\quad\forall b,y, \quad \tr(\rho_B) = 1.\\
	\end{split}
\end{equation}
To solve this heuristically, we start from random POVMs $\{\tilde{A}_{a|x}\}_{a,x}$ and alternate between the following SDP instances:
\begin{itemize}
	\item[1.] For a fixed $\{\tilde{A}_{a|x}\}_{a,x}$, solve the SDP:
	\begin{equation}
	\begin{split}
		\min_{\tilde{B}} &\sum_{a,b,x,y}c_{abxy}\tr(\tilde{A}_{a|x}\tilde{B}_{b|y}) \\
		\text{s.~t.} & \quad \sum_b \tilde{B}_{b|y} = \rho_B, \quad \tilde{B}_{b|y}\succeq 0\quad\forall b,y, \quad \tr(\rho_B) = 1,\\
	\end{split}
	\end{equation}
	and save the optimal operators $\{\tilde{B}^*_{b|y}\}_{b,y}$.
	\item[2.] Use the optimal $\tilde{B}^*_{b|y}$ found in the previous step, solve the SDP:
	\begin{equation}
	\begin{split}
		\min_{\tilde{A}} &\sum_{a,b,x,y}c_{abxy}\tr(\tilde{A}_{a|x}\tilde{B}^*_{b|y}) \\
		\text{s.~t.} & \quad \sum_a \tilde{A}_{a|x} = \openone_r, \quad \tilde{A}_{a|x}\succeq 0 \quad \forall a,x,\\
	\end{split}
	\end{equation}
	and save the corresponding minimizers $\{\tilde{A}^*_{a|x}\}_{a,x}$.
\end{itemize}

\section{Geometric reconstruction}\label{app:geometric_reconstruction}

Let $\boldsymbol{p}$ be the probability distribution we aim to characterize.
Consider that the CG method returns a probability distribution $\boldsymbol{p}_{CG}\in\mathcal{P}^{(r)}_\mathcal{M}$ such that $\norm{\boldsymbol{p}-\boldsymbol{p}_{CG}}\ll 1$.
This could indicate that $\boldsymbol{p}\in\mathcal{P}^{(r)}_\mathcal{M}$, but does not provide a certificate.
Here, we describe a sufficient certification procedure, leading to an exact convex decomposition of the target probability distribution using points certified to be in the relevant set $\mathcal{P}_{\mathcal{M}}^{(r)}$.

\subsection{General framework}

\begin{figure}
	\centering
	\includegraphics[width=0.55\linewidth]{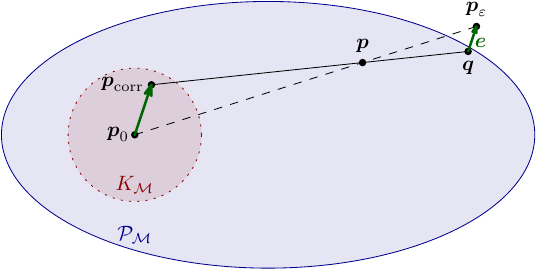}
	\caption{Geometric reconstruction representation.
		We aim to verify if $\mathbf{p}\in\mathcal{P}_\mathcal{M}$.
		We consider an extension of $\mathbf{p}$,$\mathbf{p}_\varepsilon$, along the direction defined by $\mathbf{p}-\mathbf{p}_0$, with $\mathbf{p}_0\in\mathcal{P}_\mathcal{M}$.
		We define $K_\mathcal{M}$ as a certified ball centered in $\mathbf{p}_p$ such that $K_\mathcal{M}\subset\mathcal{P}_\mathcal{M}$ and consider the point $\mathbf{q}$ to be a feasible point returned by the CG framework when targeting $\mathbf{p}_\varepsilon$.
		The triangles with vertices $\{\boldsymbol{p},\boldsymbol{q},\boldsymbol{p}_\varepsilon\}$ and $\{\boldsymbol{p},\boldsymbol{p}_{\mathrm{corr}},\boldsymbol{p}_0\}$ are similar hence $\norm{\boldsymbol{e}}/\varepsilon=\norm{\boldsymbol{p}_{\mathrm{corr}}-\boldsymbol{p}_0}_F$.
		We certify that $\mathbf{p}\in\mathcal{P}_\mathcal{M}$ if $\boldsymbol{p}_{\mathrm{corr}}\in K_\mathcal{M}$ can be found such that $(1+\varepsilon)\boldsymbol{p}=\boldsymbol{q}+\varepsilon\boldsymbol{p}_{\mathrm{corr}}$, for $\mathbf{q}\in\mathcal{P}_\mathcal{M}$.
	}
	\label{fig:geometric}
\end{figure}

Consider a reference realization obtained by measuring the POVMs $\{A_{a|x}\}_{a,x}$ and $\{B_{b|y}\}_{b,y}$, compatible with the measurement assumption $\mathcal{M}$, onto the maximally mixed state $\rho=\openone/D$, where $D=d_{\mathrm A}d_{\mathrm B}$:
\begin{equation}\label{eq:p_0}
	p_0(a,b|x,y)=\dfrac{\tr(A_{a|x})\tr(B_{b|y})}{D}.
\end{equation}
Here, Alice's outcomes and inputs are indexed by $a\in\{1,\ldots,o_{\mathrm A}\}$ and $x\in\{1,\ldots,m_{\mathrm A}\}$, respectively, and similarly ${b\in\{1,\ldots,o_{\mathrm B}\}}$ and $y\in\{1,\ldots,m_{\mathrm B}\}$ for Bob.
Trusted measurement operators are fixed by the scenario whereas untrusted POVMs are chosen as part of the reference realization.
Clearly, $\boldsymbol p_0\in\mathcal{P}^{(r)}_\mathcal{M}$ for any $r$ and independently of the measurement reference choice.
For a given $\varepsilon > 0$, consider the elongation of the target probability distribution $\boldsymbol{p}_\varepsilon=\boldsymbol{p}+(\boldsymbol{p}-\boldsymbol{p}_0)\varepsilon=(1+\varepsilon)\boldsymbol{p}-\varepsilon\boldsymbol{p}_0$.
We run the CG method with this target and obtain the feasible approximation $\boldsymbol{q}\in\mathcal{P}_{\mathcal{M}}^{(r)}$.
Next, we define the residual and correction point as
\begin{equation}\label{eq:reconstruction_correction}
	\boldsymbol{e} = \boldsymbol{p}_{\varepsilon}-\boldsymbol{q}, \qquad \boldsymbol{p}_{\mathrm{corr}} = \boldsymbol{p}_0+\frac{\boldsymbol{e}}{\varepsilon},\qquad\text{which implies}\qquad \boldsymbol{p} = \frac{1}{1+\varepsilon}\boldsymbol{q} + \frac{\varepsilon}{1+\varepsilon} \boldsymbol{p}_{\mathrm{corr}}.
\end{equation}
Both coefficients are positive and sum to one.
Therefore, if $\boldsymbol{p}_{\mathrm{corr}}$ admits a separable realization compatible with $\mathcal{M}$, convexity gives $\boldsymbol{p}\in\mathcal{P}_{\mathcal{M}}^{(r)}$.
\cref{fig:geometric} illustrates this construction.
All balls below are relative to the appropriate normalized affine space: the image of trace-one Hermitian operators under the trusted measurement map, the image of normalized no-signaling Hermitian assemblages in the steering scenario, or the normalized no-signaling space in the Bell scenario.
The correction must lie in that affine space.
To certify the correction point, suppose that there exists a ball $K_\mathcal{M}$ centered in $\boldsymbol{p}_0$ such that $K_{\mathcal{M}}\subseteq\mathcal{P}_{\mathcal{M}}^{(1)}$.
Then, if we consider $R_\mathcal{M}$ to be the radius of $K_\mathcal{M}$, then $\boldsymbol{p}\in\mathcal{P}^{(r)}_\mathcal{M}$ whenever
\begin{equation}
	\norm{\boldsymbol{p}_{\mathrm{corr}}-\boldsymbol{p}_0}=\dfrac{\norm{\boldsymbol{e}}_F}{\varepsilon}\leq R_\mathcal{M} \quad \implies \quad \norm{\boldsymbol{p}_\varepsilon-\boldsymbol{q}}_F\leq \varepsilon R_\mathcal{M}.
\end{equation}
Requiring the entire ball to admit separable realizations is a stronger sufficient condition, since $\mathcal{P}^{(1)}_\mathcal{M}\subseteq\mathcal{P}^{(r)}_\mathcal{M}$.
In the following sections, we construct suitable reference distributions and certified radii for each measurement scenario.
For this, we write $\boldsymbol{h}=\boldsymbol{e}/\varepsilon$, so that the correction to the probability distribution reads $\boldsymbol{p}_{\mathrm{corr}}=\boldsymbol{p}_0+\boldsymbol{h}$.
For fixed POVMs, if it is produced by a state $\rho'=\rho_0+\Delta$, we have
\begin{equation}\label{eq:h}
	h(a,b|x,y)=\tr[(A_{a|x}\otimes B_{b|y})\Delta], \qquad \Delta=\Delta^\dagger,\qquad \tr(\Delta)=0.
\end{equation}
Multiple $\Delta$ may produce the same shift $\boldsymbol{h}$.
In what follows, we choose the solution $\Delta$ that minimizes the Frobenius norm $\norm{\Delta}_F^2$.

\subsection{Trusted measurements}\label{app:geometric_trusted}

When both parties' measurements are trusted, the bipartite separable-ball theorem \cite{Gurvits2003}, guarantees that $\rho'=\openone/D+\Delta$ is positive and separable whenever $\Delta$ is Hermitian, traceless, and
\begin{equation}\label{eq:bound_delta}
	\norm{\Delta}_F\leq\dfrac{1}{\sqrt{D(D-1)}}.
\end{equation}
Our objective then reduces to finding a relation between $\norm{\boldsymbol{h}}_F$ and $\norm{\Delta}_F$ to obtain a sufficient radius in probability space.
For this, we first note that any $\Delta$ satisfying \cref{eq:h} can be written as a linear combination of elements in the span of the tensor product of the measurements $A_{a|x}\otimes B_{b|y}$ and its orthogonal space.
The orthogonal component cannot influence the probabilities, therefore we can ignore it and write
\begin{equation}
	\Delta=\sum_{a,b,x,y}c_{abxy}A_{a|x}\otimes B_{b|y}=\sum_{i}c_{i}E_{i}, \qquad i=(a,b,x,y)
\end{equation}
for some real coefficients $c_{abxy}$ and where we introduced the global measurement operators $E_{abxy}=A_{a|x}\otimes B_{b|y}$.
Using the same argument it follows that this is also the quantity that minimizes the Frobenius norm.
The shift is then
\begin{equation}
	h_i=\sum_j \tr(E_i E_j)c_j, \quad \boldsymbol{h}=\boldsymbol{G}\boldsymbol{c}, \qquad G_{i,j}=\tr(E_iE_j),
\end{equation}
where we recognized that $\boldsymbol{G}$ is the Gram matrix containing the inner products of the measurements.
It is positive semidefinite by construction and has zero eigenvalues only when the measurement effects are linearly dependent.
Using this, we write the two squared norms as
\begin{equation}\label{eq:ent_norms}
	\norm{\boldsymbol{h}}_F^2=\boldsymbol{c}^T\boldsymbol{G}^T\boldsymbol{G}\boldsymbol{c}=\boldsymbol{c}^T\boldsymbol{G}^2\boldsymbol{c}\qquad\text{and}\qquad \norm{\Delta}_F^2=\sum_{i,j}c_i\tr(E_iE_j)c_j=\boldsymbol{c}^T\boldsymbol{G}\boldsymbol{c}.
\end{equation}
Writing $\boldsymbol{G}$ in its spectral decomposition $\boldsymbol{G}=\sum_i\lambda_iu_iu_i^T$, where the $\boldsymbol{u}_i$ form an orthonormal eigenbasis and using the same basis to write the coefficients $\boldsymbol{c}=\sum_it_iu_i$, the two norms in \cref{eq:ent_norms} become
\begin{equation}\label{eq:ent_norm_final}
	\norm{\boldsymbol{h}}_F^2=\sum_i \lambda_i^2t_i^2\qquad\text{and}\qquad \norm{\Delta}_F^2=\sum_i\lambda_it_i^2.
\end{equation}
To relate the two, we note that $G=G_A\otimes G_B$, where $G_A$ contains the inner products of Alice's measurements and similarly for Bob and $G_B$.
The minimum non-zero eigenvalue of $G$ can then be written as $\alpha\beta$ where $\alpha$ and $\beta$ are the minimum non-zero eigenvalues of $G_A$ and $G_B$.
It follows that $\lambda_i^2\geq\alpha\beta\lambda_i$ for all $i$.
Using this in \cref{eq:ent_norm_final}, we obtain
\begin{equation}
	\alpha\beta\norm{\Delta}_F^2\leq\norm{\boldsymbol{h}}_F^2\quad \implies \quad \norm{\Delta}_F\leq \dfrac{\norm{\boldsymbol{h}}_F}{\sqrt{\alpha\beta}}.
\end{equation}
A sufficient condition such that a valid bound on the radius is obtained is to recover \cref{eq:bound_delta}.
We can therefore choose
\begin{equation}
	R_\mathcal{E}=\sqrt{\dfrac{\alpha\beta}{D(D-1)}}.
\end{equation}

The preceding radius is valid, but its smallest positive Gram eigenvalue also accounts for operator directions that change the trace.
Since normalized states vary only by traceless perturbations, restricting the measurement map to that subspace gives a sharper sufficient radius.

Formally, in the real Hilbert space of Hermitian operators with the standard trace scalar product, define the projection onto its traceless subspace by $\Pi_0(X)=X-(\tr(X)/D)\openone$.
For each joint effect $E_i=A_{a|x}\otimes B_{b|y}$, set $F_i=\Pi_0(E_i)=E_i-p_{0,i}\openone$, where $p_{0,i}=\tr(E_i)/D$ is the corresponding maximally mixed probability.
Every admissible perturbation $\Delta$ is traceless, so $h_i=\tr(E_i\Delta)=\tr(F_i\Delta)$.
Thus removing the identity component changes no probability shift; it restricts the eigenvalue calculation to trace-preserving state changes.

The Gram matrix $\boldsymbol{G}_0$ of these traceless effects has entries
\begin{equation}\label{eq:traceless_gram}
		(G_0)_{ij}=\tr(F_iF_j)=\tr(E_iE_j)-p_{0,j}\tr(E_i)-p_{0,i}\tr(E_j)+p_{0,i}p_{0,j}\tr(\openone)=G_{ij}-D p_{0,i}p_{0,j}.
\end{equation}
In vector notation, $\boldsymbol{G}_0=\boldsymbol{G}-D\boldsymbol{p}_0\boldsymbol{p}_0^T$.

A shift compatible with the fixed measurements must lie in $\operatorname{ran}(\boldsymbol{G}_0)$.
For such a shift, we have $\Delta_{\min}=\sum_i c_iF_i$, with $\boldsymbol{c}=\boldsymbol{G}_0^+\boldsymbol{h}$ and $+$ denoting the Moore--Penrose pseudoinverse.
It reproduces the shift because $\boldsymbol{G}_0\boldsymbol{G}_0^+\boldsymbol{h}=\boldsymbol{h}$.
Every other $\Delta$ differs by an element of the kernel of the measurement map, orthogonal to this $\Delta_{\min}$.
Therefore
\begin{equation}\label{eq:traceless_lift_norm}
	\norm{\Delta_{\min}}_F^2
	=\boldsymbol{h}^T\boldsymbol{G}_0^+\boldsymbol{h}
	\leq\frac{\norm{\boldsymbol{h}}_2^2}{\gamma},
	\qquad\text{where}\qquad \gamma=\lambda_{\min}^+(\boldsymbol{G}_0).
\end{equation}
Combining this with \cref{eq:bound_delta} yields the refined radius
\begin{equation}\label{eq:traceless_radius}
	R_{\mathcal E}^{(0)}=\sqrt{\frac{\gamma}{D(D-1)}}.
\end{equation}

\subsection{Steering scenario}\label{app:geometric_steering}

In the steering scenario, only Bob's POVMs are characterized.
We use as reference the probability obtained when the maximally mixed state is measured and where Alice returns each outcome with probability $1/o_A$, or equivalently the assemblage $\sigma_0=\openone/(o_Ad_B)$, leading to the correlations
\begin{equation}
	p_0(a,b|x,y)=\dfrac{\tr(B_{b|y})}{o_Ad_B}.
\end{equation}
The difference between the shifted and reference probability distributions is similarly formulated using $Z_{a|x}=\tr_\mathrm{A}[(A_{a|x}\otimes\openone)\Delta]$, representing the difference between the shifted and reference ensembles.
Using normalization of Alice's POVMs and $\tr(\Delta)=0$, \cref{eq:h} then reads
\begin{equation}
	h(a,b|x,y)=\tr(Z_{a|x}B_{b|y}), \qquad \sum_a Z_{a|x}=H \quad \forall x, \qquad \tr(H)=0.
\end{equation}
In this scenario, the assemblage shift minimizing the Frobenius norm is $Z_{a|x}=\sum_{b,y}c_{abxy}B_{b|y}=\sum_{i}c_{ax,i}B_{i}$, with $i=(b,y)$.
Using this and following the calculations of the previous section, we find
\begin{equation}\label{eq:norm_zh}
	\sqrt{\sum_{a,x}\norm{Z_{a|x}}_F^2}\leq \dfrac{\norm{\boldsymbol{h}}_F}{\sqrt{\beta}}, \qquad \beta=\lambda^+_{\mathrm{\min}}(K), \qquad K_{i,j}=\tr(B_iB_j).
\end{equation}
For the shifted ensemble $\sigma_{a|x}=\sigma_0+Z_{a|x}$ to be unsteerable it must be possible to write it as a convex combination of deterministic responses for Alice and hidden states for Bob
\begin{equation}
	\sigma_{a|x}=\sum_\lambda \delta_{a,a_x}\tau_\lambda, \qquad \sum_\lambda \tr(\tau_\lambda)=1, \qquad \tau_\lambda\succeq 0\quad\forall\lambda.
\end{equation}
The Kronecker delta is used to identify deterministic assignments of each input $x$ to a predetermined outcome $a_x$ according to a function $f_\lambda(x)=a_x$ indexed by the label $\lambda$.
There are $N=o_A^{m_A}$ such assignments.
To write such a decomposition, we first notice that the shift can be rewritten as
\begin{equation}
	Z_{a|x}=C_{a|x}+\dfrac{H}{o_A}, \qquad \sum_a C_{a|x}=0 \quad \implies \quad \sigma_{a|x}=\sigma_0+C_{a|x}+\dfrac{H}{o_A}.
\end{equation}
We use this in order to write the states prepared by Alice as a combination of $C, H/o_A, \sigma_0$,
\begin{equation}
	\tau_\lambda= t_1\sigma_0+t_2\dfrac{H}{o_A} + t_3\sum_xC_{a_x|x}\implies \sum_{\lambda:a_x=a}\tau_\lambda=t_1o_A^{m_A-1}\sigma_0+t_2o_A^{m_A-2}H+t_3o_A^{m_A-1}C_{a|x}=\sigma_0+\dfrac{H}{o_A}+C_{a|x},
\end{equation}
which is satisfied for $t_1=t_2=t_3=1/o_A^{m_A-1}$.
The ensemble prepared by Alice is then
\begin{equation}\label{eq:naive_tau}
	\tau_\lambda=\frac{1}{N}\left(\dfrac{\openone}{d_B}+H+o_A\sum_{a,x} \delta_{a,a_x}C_{a|x}\right).
\end{equation}
We aim to find the maximum radius that keeps it a valid solution, that is, ensures that $\tau_\lambda\succeq 0$ for all $\lambda$.
This is true whenever the norm of $H+o_A\sum_x C_{a_x|x}$ is smaller than $1/d_B$.
We therefore consider
\begin{equation}\label{eq:cauchy_schwartz}
	\begin{split}
		\norm{H+o_A\sum_x C_{a_x|x}}_F&=\norm{\sqrt{\dfrac{o_A}{m_A}}\left(\sqrt{\dfrac{m_A}{o_A}}H\right)+o_A\sum_{a,x}\delta_{a,a_x}C_{a|x}}_F \\
		&\leq\sqrt{\dfrac{o_A}{m_A}+\sum_{a,x}\norm{o_A\delta_{a,a_x}}^2}\sqrt{\dfrac{m_A}{o_A}\norm{H}_F^2+\sum_{a,x}\norm{C_{a|x}}_F^2}=\sqrt{\dfrac{o_A}{m_A}+m_Ao_A^2}\sqrt{\sum_{a,x}\norm{Z_{a|x}}_F^2},
	\end{split}
\end{equation}
where, in the second line, we used the Cauchy-Schwarz inequality.
Substituting into \cref{eq:norm_zh}, and asking this radius to be smaller than $1/d_B$, we obtain
\begin{equation}
	R_\mathcal{S}=\dfrac{\sqrt{\beta}}{d_B\sqrt{o_A/m_A+m_Ao_A^2}}.
\end{equation}
An improved bound can be obtained noticing that the ensemble in \cref{eq:naive_tau} is still a valid solution whenever we substitute $o_A\delta_{a,a_x}\mapsto(o_A\delta_{a,a_x}-s)$, since $\sum_aC_{a|x}=0$.
We may then select the $s$ minimizing $\sum_a(o_A\delta_{a,a_x}-s)^2=(o_A-s)^2+(o_A-1)s^2$, that is, $s=1$.
Substituting the corresponding bound in \cref{eq:cauchy_schwartz}, we find
\begin{equation}
	R_\mathcal{S}=\dfrac{\sqrt{\beta}}{d_B\sqrt{o_A/m_A+m_Ao_A(o_A-1)}}.
\end{equation}

\subsection{Bell scenario}\label{app:geometric_bell}

To obtain a bound in the scenario where all measurements are not characterized, we proceed in a similar way with respect to the previous section.
Here, we ask that the probability distribution in the ball can be defined using a local model
\begin{equation}\label{eq:prob_local}
	p'(a,b|x,y)=\sum_\lambda p(\lambda)\delta_{a,a_x}\delta_{b,b_y}.
\end{equation}
The shift $h(a,b|x,y)$ is only required to be non-signaling
\begin{equation}
	\sum_a h(a,b|x,y)=\sum_a h(a,b|x',y) \quad \forall b,x,x',y\qquad\text{and}\qquad \sum_b h(a,b|x,y)=\sum_b h(a,b|x,y') \quad \forall a,x,y,y',
\end{equation}
and with zero normalization $\sum_{a,b}h(a,b|x,y)=0$.
This means that its marginals sum to zero.
We use this to rewrite $\boldsymbol{h}$ as
\begin{equation}
	h(a,b|x,y)=\dfrac{u_x(a)}{o_B}+\dfrac{u_y(b)}{o_A}+c(a,b|x,y),
\end{equation}
where $\sum_au_x(a)=\sum_bu_y(b)=0$ and where, in order to impose $u_x(a)=\sum_b h(a,b|x,y)$, $u_y(b)=\sum_ah(a,b|x,y)$, we ask $c(a,b|x,y)$ to have vanishing marginals.
Our aim then is to find a bound on
\begin{equation}\label{eq:norm_h_bell}
	\norm{h}_2^2=\dfrac{m_B}{o_B}\sum_x\norm{u_x(\cdot)}_2^2+ \dfrac{m_A}{o_A}\sum_y\norm{u_y(\cdot)}_2^2+ \sum_{x,y}\norm{c(\cdot,\cdot|x,y)}_2^2
\end{equation}
such that $p'(a,b|x,y)=p_0(a,b|x,y)+h(a,b|x,y)$ has a decomposition as in \cref{eq:prob_local}, where the center of the ball is the uniform probability distribution, $p_0(a,b|x,y)=1/(o_Ao_B)$.
To find a valid bound we start by defining a candidate $p(\lambda)$.
By following a procedure similar to the previous section, we obtain
\begin{equation}
	p(\lambda)=\dfrac{1}{N}\left( 1+o_A\sum_xu_x(a_x) +o_B\sum_yu_y(b_y)+o_Ao_B\sum_{x,y}c(a_x,b_y|x,y)\right)=\dfrac{1+w(\lambda)}{N},
\end{equation}
where we conveniently defined $N=o_A^{m_A}o_B^{m_B}$.
It is easy to show that this distribution fulfills \cref{eq:prob_local}.
A valid radius for the ball must also verify $p(\lambda)\geq 0$.
For this to hold, it is sufficient that $|w(\lambda)|\leq 1$ for every $\lambda$.
We therefore consider
\begin{equation}
	\begin{split}
		\norm{w(\lambda)}_2&= \norm{o_A\sqrt{\dfrac{m_A}{m_B}}\sum_x \sqrt{\dfrac{m_B}{m_A}}u_x(a_x)+ o_B\sqrt{\dfrac{m_B}{m_A}}\sum_y \sqrt{\dfrac{m_A}{m_B}}u_y(b_y)+ o_Ao_B\sum_{x,y}c(a_x,b_y|x,y)}_2\\
		&\leq\underbrace{\sqrt{o_A^2o_B\dfrac{m_A}{m_B}\left(1-\dfrac{1}{o_A}\right)+ o_Ao_B^2\dfrac{m_B}{m_A}\left(1-\dfrac{1}{o_B}\right)+ o_A^2o_B^2m_Am_B\left(1-\dfrac{1}{o_A}\right)\left(1-\dfrac{1}{o_B}\right)}}_{L_\mathcal{B}}~\norm{h}_2
	\end{split}
\end{equation}
where in the second passage we used the Cauchy-Schwarz inequality with centered outcome indicators (using the vanishing marginal sums) and substituted \cref{eq:norm_h_bell}.
Thus, provided $L_\mathcal{B}>0$, a sufficient radius ensuring $|w(\lambda)|\leq 1$ for every $\lambda$ is
\begin{equation}
	R_\mathcal{B}=\dfrac{1}{L_\mathcal{B}}.
\end{equation}

\section{Schmidt number witness criterion}\label{app:witness}

In this appendix, we show how to efficiently compute numerical upper bounds on the Schmidt number of bipartite states when Alice's measurements are projections onto a basis and Bob measures the transposed projectors.
In \cref{app:thm_1} we show how the witness is obtained, in \cref{app:gram} we provide an efficient way to numerically evaluate the value of the witness for any state.
Then, in \cref{app:analytical} we show how a fully analytical witness can be obtained.
We further show in \cref{app:derivation_CGLMP} how to adapt the witness to the CGLMP measurements introduced in the main text.
Finally, in \cref{app:comparison} we compare the analytical and numerical results.

\subsection{Proof of \texorpdfstring{\cref{theorem:1}}{Observation 1}}\label{app:thm_1}

Recall that $P_{k|l}=\ketbra{e_{k|l}}{e_{k|l}}$ denotes Alice's projectors for outcome $k$ when selecting the basis $l$, while Bob measures $P_{k|l}^{T}$.
For any outcome $k$ and basis $l$,
\begin{equation}
	P_{k|l}\otimes P_{k|l}^T\ket{\Phi^+}=\dfrac{1}{\sqrt{d}}\ket{e_{k|l}}\ket{e_{k|l}^*}=\dfrac{1}{\sqrt{d}}\mathrm{Vec}(P_{k|l}),
\end{equation}
where Vec indicates the vectorization operation, acting as $\mathrm{Vec}(\ketbra{i}{j})=\ket{i,j}$.
It follows that $\ket{\Phi^+}$ is an eigenvector of $W$,
\begin{equation}
	W\ket{\Phi^+}=\dfrac{m}{\sqrt{d}}\mathrm{Vec}(\openone_d)=m\ket{\Phi^+}.
\end{equation}
Moreover $m$ is the largest eigenvalue of $W$ since
\begin{equation}
	0\preceq \sum_{k,l}P_{k|l}\otimes P^T_{k|l}\preceq \sum_{k,l}P_{k|l}\otimes\openone_d=m\openone_{d^2}.
\end{equation}
We use this to bound the witness
\begin{equation}
	W=m\Phi^+ + (\openone-\Phi^+)W(\openone-\Phi^+)\preceq m\Phi^+ +\lambda_\perp(\openone-\Phi^+).
\end{equation}
Taking the expectation value in $\rho_{\mathrm{AB}}$ then leads to
\begin{equation}\label{eq:C5}
	\tr(\rho_{\mathrm{AB}}W)\leq \lambda_\perp + \tr(\rho_\mathrm{AB}\Phi^+)(m-\lambda_\perp)\leq \lambda_\perp+\dfrac{r}{d}(m-\lambda_\perp),
\end{equation}
where in the last step we used the fidelity criterion, $\tr(\rho_{\mathrm{AB}}\Phi^+)\leq r/d$, and that since $m$ is the maximum eigenvalue of $W$, $m-\lambda_\perp\geq0$.

\subsection{Gram matrix reformulation}\label{app:gram}

As aforementioned, the last numerical step required in \cref{eq:C5} is the evaluation of the eigenvalue $\lambda_\perp$.
Even this step may become too expensive with increasingly high local dimensions, due to the matrix multiplications required to build the witness along with direct eigenvalue calculation of matrices of size in the thousands.
Here, we show how this can be avoided, leading to a fast eigenvalue computation.

First, we first notice that
\begin{equation}\label{eq:C6}
	\lambda_\perp= \norm{(\openone-\Phi^+)W(\openone-\Phi^+)}_\infty = \norm{W-m\Phi^+}_\infty,
\end{equation}
where we used that $\ket{\Phi^+}$ is an eigenvector of $W$ with corresponding eigenvalue $m$ and removed the zero contributions of the product arising from orthogonal components.
Next, we rewrite the operator we wish to bound as
\begin{equation}
	W-m\Phi^+=\sum_{k,l}\ketbra{e_{k,l}}{e_{k,l}}\otimes\ketbra{e_{k,l}^*}{e_{k,l}^*}-\dfrac{1}{md}\sum_{k,l}\ket{e_{k,l}}\ket{e_{k,l}^*} \sum_{t,s} \bra{e_{t,s}}\bra{e_{t,s}^*},
\end{equation}
where we used the completeness relation to write the maximally entangled state using the basis measured.
In this form, it becomes apparent that the operator can be expressed as function of a single vector
\begin{equation}
	W-m\Phi^+=\sum_{k,l}\ketbra{\psi_{k,l}}{\psi_{k,l}}, \qquad \ket{\psi_{k,l}}=\ket{e_{k,l}}\ket{e_{k,l}^*}-\dfrac{1}{d}\sum_{t} \ket{e_{t,l}}\ket{e_{t,l}^*},
\end{equation}
as can be easily verified by direct calculation.
The key idea we use is that the singular values of the matrices $VV^\dagger$ and $V^\dagger V$ are the same.
Hence, we can equivalently look for the largest eigenvalue of the Gram matrix $G$ with entries $G^{l,l'}_{k,k'}=\braket{\psi_{k,l}}{\psi_{k',l'}}$,
\begin{equation}
	G^{l,l'}_{k,k'}=\braket{e_{k,l}, e_{k,l}^*}{e_{k',l'}, e_{k',l'}^*}-\dfrac{1}{d}\left(\bra{e_{k,l}, e_{k,l}^*}\sum_t\ket{e_{t,l'}, e_{t,l'}^*}+\mathrm{c.c.}\right)+\dfrac{1}{d^2}\sum_t\bra{e_{t,l}, e_{t,l}^*}\sum_{t'}\ket{e_{t',l'}, e_{t',l'}^*}=\eta^{l,l'}_{k,k'}-\dfrac{1}{d},
\end{equation}
where c.c.
indicates the complex conjugate and we defined the basis overlap $\eta_{k,k'}^{l,l'}=\langle{e_{k,l}, e_{k,l}^*}|{e_{k',l'}, e_{k',l'}^*}\rangle$.
This enables cheaper eigenvalue calculation making the numerical solution able to reach high dimensions as long as the Gram matrix size remains reasonable.

\subsection{Alternative analytical bound}\label{app:analytical}

When looking at the blocks indexed by the basis $l,l'$, the structure of $G$ is particularly simple.
Denoting by $J_d$ the $d$-dimensional matrix with all entries equal to one, we obtain
\begin{equation}
	G^{l,l'}=\begin{cases}
		\openone_d-\dfrac{J_d}{d} & l=l',\\
		\eta^{l,l'} -\dfrac{J_d}{d} & l\neq l',
	\end{cases}
\end{equation}
where $\eta^{l,l'}=\sum_{k,k'}\eta_{k,k'}^{l,l'}\ketbra{k}{k'}$.
To bound the largest eigenvalue of $G$, we consider a normalized vector $z$ divided in blocks $z_l$:
\begin{equation}\label{eq:C11}
	z^\dagger G z\leq \sum_l \norm{\openone_d-\dfrac{J_d}{d}}_\infty\norm{z_l}^2 + \sum_{l, l'\neq l}\norm{\eta^{l,l'}-\dfrac{J_d}{d}}_\infty\norm{z_l}\norm{z_{l'}}=1+\sum_{l, l'\neq l}\norm{\eta^{l,l'}-\dfrac{J_d}{d}}_\infty\norm{z_l}\norm{z_{l'}},
\end{equation}
where we noticed that both the maximum eigenvalue of $G^{l,l}$ and the norm of $z$ are equal to one.
The remaining element can be upper bounded noting that for any operator $X$, $\norm{X}_\infty\leq\norm{X}_F$.
We therefore consider
\begin{equation}\label{eq:C12}
	\norm{\eta^{l,l'}-\dfrac{J_d}{d}}_F^2=\sum_{k,k'}\left(\eta^{l,l'}_{k,k'}\right)^2-\dfrac{1}{d}\sum_{k,k'}\eta^{l,l'}_{k,k'}J_{k',k}-\dfrac{1}{d}\sum_{k,k'}J_{k,k'}\eta^{l,l'}_{k',k}+1=\sum_{k,k'}\left(\eta^{l,l'}_{k,k'}\right)^2-1,
\end{equation}
where in the last step we used the fact that $\eta^{l,l'}$ is doubly stochastic, leading to $\sum_{k'}\eta^{l,l'}_{k,k'}J_{k',k}=1$ and similarly for $\sum_{k'}J_{k,k'}\eta^{l,l'}_{k',k}$.
An alternative bound can be obtained by noting that the a doubly stochastic matrix $\eta^{l,l'}$ can be rewritten as
\begin{equation}
	\eta^{l,l'} = \dfrac{J_d}{d}(1- \delta^{l,l'})+ \delta^{l,l'} D^{l,l'}, \qquad \delta^{l,l'} = 1-d\min\limits_{k,k'}\eta^{l,l'}_{k,k'}\quad \mathrm{where } \quad \sum_k D^{l,l'}_{k,k'}=\sum_{k'} D^{l,l'}_{k,k'}=1, \quad D^{l,l'}_{k,k'}\geq 0 \quad \forall l,l',k,k'.\nonumber
\end{equation}
This leads to
\begin{equation}\label{eq:C14}
	\norm{\eta^{l,l'}-\dfrac{J_d}{d}}_\infty = \norm{\dfrac{J_d}{d}(1-\delta^{l,l'})+\delta^{l,l'} D^{l,l'}-\dfrac{J_d}{d}}_\infty = \delta^{l,l'}\norm{D^{l,l'}-\dfrac{J_d}{d}}\leq \delta^{l,l'}.
\end{equation}
For bounding the witness, we select the minimum between \cref{eq:C12,eq:C14}:
\begin{equation}
	\mathcal{T}_{l,l'}=\min\left\lbrace \sqrt{\sum_{k,k'}\left(\eta^{l,l'}_{k,k'}\right)^2-1}, ~\delta^{l,l'} \right\rbrace
\end{equation}
Substituting into \cref{eq:C11} we get
\begin{equation}\label{eq:C16}
1+\sum_{l, l'\neq l}\mathcal{T}_{l, l' \neq l}\norm{z_l}\norm{z_{l'}}\leq 1+ t^T\mathcal{T}t\leq 1+ \norm{t}_2\norm{\mathcal{T}t}_2=1+\norm{\mathcal{T}t}_2,
\end{equation}
where we used the Cauchy-Schwarz inequality in the last inequality and defined $\mathcal{T}=\sum_{l,l'\neq l}\mathcal{T}_{l,l'}\ketbra{l}{l'}$.
To proceed, we write
\begin{equation}
	\norm{\mathcal{T}t}_2=\sqrt{\sum_l \bigg(\sum_{l'\neq l} \mathcal{T}_{l,l'}t_{l'}\bigg)^2}=\sqrt{\sum_l \bigg(\sum_{l'\neq l} \sqrt{\mathcal{T}_{l,l'}}\sqrt{\mathcal{T}_{l,l'}}t_{l'}\bigg)^2}\leq \sqrt{\sum_l \bigg(\sum_{l'\neq l}\mathcal{T}_{l,l'}\bigg)\cdot\bigg(\sum_{l'\neq l}\mathcal{T}_{l,l'}t_{l'}^2\bigg)}.
\end{equation}
For each $l$, this is a convex combination with coefficients $t_{l'}^2$, we can therefore upper bound the sum in $l'$ with the maximum obtained for each $l$.
Using $c_l=\sum_{l'\neq l}\mathcal{T}_{l,l'}$, substituting into \cref{eq:C16} and recalling the definition of $\lambda_\perp$ lead to
\begin{equation}\label{eq:C18}
	\lambda_\perp=\max_{\norm{z}_2=1}z^\dagger G z \leq 1+\sqrt{\max\limits_{l'}\sum_l c_l\mathcal{T}_{l,l'}}.
\end{equation}

\subsection{Derivation of the witness from CGLMP measurements}\label{app:derivation_CGLMP}

We consider the measurements used in the CGLMP scenario \cite{CGLMP}.
There, Alice measures $A_{a|x}=\ketbra{u_{a|x}}{u_{a|x}}$ and Bob $B_{b|y}=\ketbra{v_{b|y}}{v_{b|y}}$, where
\begin{equation}\label{eq:C20}
	\ket{u_{a|x}}=\frac{1}{\sqrt{d}}\sum_{j=0}^{d-1}\exp\left[\frac{2\mathrm{i}\pi}{d} j(a+\alpha_x)\right]\ket{j}
	\qquad\text{and}\qquad
	\ket{v_{b|y}}=\frac{1}{\sqrt{d}}\sum_{j=0}^{d-1}\exp\left[\frac{2\mathrm{i}\pi}{d} j(-b+\beta_y)\right]\ket{j},
\end{equation}
with $a,b=0,\ldots,d-1$, $x,y\in\{1,2\}$, $\alpha_1=0$, $\alpha_2=1/2$, $\beta_1=1/4$, and $\beta_2=-1/4$.
Our aim is to express the witness $W=\sum_{a,x}A_{a|x}\otimes A_{a|x}^T$ as a combination of Alice's and Bob's measurements.
That is, we look for coefficients $c_{abxy}$ such that
\begin{equation}
	W=\sum_{a,b,x,y}c_{abxy}A_{a|x}\otimes B_{b|y},
\end{equation}
from which the condition $\sum_{b,y}c_{abxy}B_{b|y}=A_{a_x}^T$ follows.
Using \cref{eq:C20}, this reads
\begin{equation}
	\dfrac{1}{d}\sum_{j,k}\exp\left[\dfrac{2\mathrm{i}\pi}{d}(k-j)(a-\alpha_x)\right]\ketbra{j}{k}=
	\sum_{b,y}c_{abxy}
	\dfrac{1}{d}\sum_{j,k}\exp\left[\dfrac{2\mathrm{i}\pi}{d}(j-k)(-b+\beta_y)\right]\ketbra{j}{k}.
\end{equation}
For every $j$ and $k$ it must then be
\begin{equation}
	\sum_{b,y}c_{abxy}\exp\left[\dfrac{2\mathrm{i}\pi}{d}(j-k)(b-\beta_y)\right] = \exp\left[\dfrac{2\mathrm{i}\pi}{d}(j-k)(a+\alpha_x)\right].
\end{equation}
For the equality to hold for $j=k$, we must have $\sum_{b,y}c_{abxy}=1$.
Using this and solving for $j\neq k$, we obtain
\begin{equation}
	c_{abxy}= \dfrac{1}{2d} \sum_{j,k} \exp \left[\dfrac{2\mathrm{i}\pi}{d}(j-k)(-b+\beta_y+a+\alpha_x)\right].
\end{equation}

\subsection{Comparison of the bounds}\label{app:comparison}

In \cref{eq:C18} and~\cite{li2025high}, the eigenvalues of $W$ in the subspace orthogonal to $\Phi^+$ are bounded analytically by a quantity which depends on the set of minimum and maximum bases overlaps.
In \cref{theorem:1} the eigenvalues are evaluated directly, yielding an equally strong or tighter criterion.

It remains to be determined whether this improvement is useful in practice or has little impact on the resulting bounds and how the analytical criteria compare.
To this end, we first compare the three bounds for CGLMP measurements, which, as shown in \cref{app:derivation_CGLMP}, can be used to construct our witness.
Specifically, we consider a source producing the maximally entangled state $\ket{\Phi^+}=\frac{1}{\sqrt d}\sum_{i=1}^{d}\ket{i,i}$ subject to uniform noise,
\begin{equation}
	\rho_{\mathrm{AB}}=v\ketbra{\Phi^+}{\Phi^+}+(1-v)\frac{\openone}{d^2},
\end{equation}
with $v\in[0,1]$ indicating the state visibility.
For each criterion, we find the minimum value of $v$ such that the maximum Schmidt number $r=d$ can be certified.
We denote the corresponding thresholds by $v_\mathrm{Li}$, $v_\mathrm{new}$, and $v_\mathrm{opt}$, referring to~\cite{li2025high}, \cref{eq:C18}, and \cref{theorem:1}, respectively.
Our results are displayed in \cref{tab:cglmp_comparison}.
The new analytical bound provides a nontrivial bound in all dimensions, whereas the previously known criterion is informative only in dimension $d=2$.
The direct calculation of the eigenvalues remains the preferable route, enlarging the admitted noise threshold in all dimensions $d>2$.
\begin{table}[t]
	\centering
	\begin{tabular}{|l||c|c|c|}
		\hline
		$d$ & $v_\mathrm{Li}$ & $v_\mathrm{new}$ & $v_\mathrm{opt}$ \\
		\hline
		2  & 0.5 & 0.5    & 0.5    \\
		3  & 1   & 0.8679 & 0.8333 \\
		4  & 1   & 0.9512 & 0.9167 \\
		5  & 1   & 0.9750 & 0.9500 \\
		6  & 1   & 0.9821 & 0.9667 \\
		7  & 1   & 0.9881 & 0.9762 \\
		8  & 1   & 0.9907 & 0.9821 \\
		9  & 1   & 0.9931 & 0.9861 \\
		10 & 1   & 0.9943 & 0.9889 \\
		11 & 1   & 0.9955 & 0.9909 \\
		12 & 1   & 0.9961 & 0.9924 \\
		\hline
	\end{tabular}
	\caption{
		Critical visibility for certifying a Schmidt number $r=d$ for different dimensions $d$.
		The values using~\cite{li2025high}, \cref{eq:C18}, and \cref{theorem:1} are denoted by $v_\mathrm{Li}$, $v_\mathrm{new}$, and $v_\mathrm{opt}$, respectively.
	}
	\label{tab:cglmp_comparison}
\end{table}
It may be argued that these conclusions depends on the example chosen.
To clarify whether that is the case, we compare the bounds for $10^6$ random measurement configurations in dimension $d=10$.
In each example, we consider the projectors used by Alice and Bob to arise from random unitary transformations $\{U_l\}_{l=1}^m$ on the computational basis,
\begin{equation}
	P_{k|l}= U_l \ketbra{k}{k} U^\dagger_l,
\end{equation}
and find the minimum value of $v$ certifying $r=d$, when $m=2$.
We obtain
\begin{equation}
	\overline{v}_\mathrm{Li}=1.0;\qquad \overline{v}_\mathrm{new}\approx0.9941\pm0.0039; \qquad \overline{v}_\mathrm{opt}\approx0.9728\pm 0.0029;
\end{equation}
where each value is reported with the corresponding standard deviation, except from $\overline{v}_\mathrm{Li}$ that remains trivial in all cases.

\end{document}